# A Distant Molecule Exposes Errors in the Reactivity Trends of Machine-Learned Interatomic Potentials

**Hossein Batebi***

*Department of Physics, Freie Universität Berlin, Arnimallee 14, 14195 Berlin, Germany*

* Corresponding author. ORCID: 0000-0002-0714-9700

## Abstract

Chemists adjust the rate of a reaction by changing substituents, even far from the bonds that form or break. Potentials learned from quantum chemical data predict such effects at low cost, but not necessarily for the right reason. Many potentials adjust atomic charges over the entire system, which is known to let charge pass between distant molecules. Here we show that this artifact is related to errors in predicted reactivity trends and that a local charge adjustment suppresses it. As a test, we placed nitrobenzene or N,N-dimethylaniline 100 Å away from a reaction, where exchanging them has no influence. In 18 of 24 released models, the exchange changed the barrier of ester hydrolysis or a Diels–Alder reaction, by up to 1.9 kcal/mol, whereas genuine remote effects are about 1 kcal/mol. This false effect tracked the direction of errors for bonded substituents, and five models with a large false effect contradicted published rate constants. We then trained twelve models further with a global or local charge adjustment. Both versions reached a mean error of 0.22 kcal/mol for new esters, but their errors for the Diels–Alder reaction, which was absent from training, were 0.74 and 0.39 kcal/mol. The local version repaired the trends on average, but not the absolute barriers. The test does not detect models that transmit too little of an effect and was not informative for aldehyde hydration. The test is provided as a program, requires no reference data and reveals whether a model responds to a molecule that cannot matter.

## Introduction

Chemists tune reactions by changing groups that do not themselves react. A nitro group on an aromatic ring accelerates the hydrolysis of a neighboring ester, a dimethylamino group slows it, and the regularity of such substituent effects has supported mechanistic reasoning since Hammett related them to a single set of constants.[1,2] The effect persists, although weakened, when a second ring, a double bond or a heteroatom separates the substituent from the reacting center.[3] The hydrolysis of substituted biphenylcarboxylates is a classical example.[4] These remote effects typically amount to 1 kcal/mol or less, yet change rates severalfold and are what a chemist hopes to predict before preparing a series of compounds.

Machine-learned interatomic potentials are increasingly used for such predictions. They learn from a large number of quantum chemical calculations and return energies and forces at a small fraction of the original cost.[5,6] Recent models have been trained on several million calculations along reaction pathways[7] or on more than one hundred million molecular calculations,[8] and they have been applied to the small energy differences between competing transition states that determine selectivity.[9] Their quality is commonly reported as an average error over a test set, although a low error does not ensure correct behavior in applications.[10] It also does not reveal whether a model has learned how a substituent acts.

Remote substituents are demanding because most potentials describe each atom by its surroundings within several ångströms and can therefore miss electronic effects that extend along a conjugated chain.[11] To extend this range, several models assign a charge to every atom and then correct these charges so that they add up to the total charge of the system, an idea with a long history in molecular modeling.[12–15] In the simplest form of this correction, the surplus is distributed over all atoms irrespective of their distance. Spurious transfer of charge has been reported for models based on charge equilibration.[16] Geng and Cao recently demonstrated that the global distribution allows charge to pass between distant molecules, even neutral ones, so that their energy differs from the sum of the individual energies.[17] More generally, exact conditions that require no reference calculation have been proposed as tests of learned potentials.[10] What such an artifact means for predicted trends in reactivity has not been examined to our knowledge. The concern is familiar from machine learning, where a model may reach a correct answer through a feature that is unrelated to the actual cause.[18]

Here we ask a precise question: when a learned potential predicts that a remote substituent changes a barrier, does the effect travel through the molecule? We first established the remote effects on two reactions of opposite electronic demand by density functional theory (DFT). We then removed the bond between substituent and reacting center altogether and placed the substituted benzene 100 Å away, where its true influence is zero. Any influence that remains in a model, which we refer to as the false effect, must have reached the reaction by a path that does not exist in nature. The contribution of this work is threefold. First, the false effect is present in most models that balance charge over the entire system and is related to their errors for real remote substituents, which connects a known artifact with the reactivity trends that chemists interpret. Second, additional training on correct reference data can improve the trends of one reaction while enlarging the false effect and worsening the trends of another. Third, a local form of the charge correction closes this path and, together with further training, repairs the trends of the twelve AIMNet2 models on average, although at a cost for the absolute barriers.

# Results

## Remote Substituents Shift the Two Barriers in Opposite Directions

We selected two reactions that respond to a substituent in opposite ways. The first is the hydrolysis of a methyl benzoate, in which a water molecule attacks the ester carbon while a second water molecule relays the proton (Figure 1a). The attacked carbon gains electron density, and an electron-withdrawing group should therefore lower the barrier. The second is the Diels–Alder reaction of a 2-arylfuran with maleic anhydride (Figure 1b), in which the furan donates electron density and an electron-withdrawing group should raise the barrier. Five substituents ($NMe_2$, OMe, H, CN and $NO_2$) were attached to the far end of a molecular bridge, and the difference between the barriers for $NO_2$ and $NMe_2$, the strongest acceptor and donor, serves as a single measure of the remote effect. To isolate the electronic contribution, the geometry of the reacting center was kept identical within each series. All reactions and bridges are defined in Figure S1.

The DFT calculations confirmed this expectation for every bridge (Figure 1c,d, Tables S1 and S2). With the substituent directly on the ring that carries the reacting group, replacing $NMe_2$ by $NO_2$ lowered the ester barrier by 3.17 kcal/mol and raised the endo Diels–Alder barrier by 2.82 kcal/mol. A second ring reduced these values to −1.09 and +1.15 kcal/mol, or 34% and 41% of the direct effect. Across ten bridges for the ester and seven for the Diels–Alder reaction, the remote effect ranged from −0.22 to −1.41 and from +0.51 to +1.48 kcal/mol, respectively, and its sign never changed. The conjugated azo group transmitted most in both reactions, whereas a chain of four rings transmitted only 7% of the direct ester effect.

Two controls support these reference values (Table S3). For the biphenyl ester, a second density functional gave −1.08 instead of −1.09 kcal/mol, and full relaxation of all atoms gave −0.87 kcal/mol, so that the trend is neither a feature of one functional nor a consequence of the fixed geometry. The attenuation by the second ring also agrees qualitatively with experiment, since the measured substituent effects on the alkaline hydrolysis of biphenylcarboxylates are about one fourth of those of benzoates,[4,19] compared with about one third in our gas-phase calculations. Together, the two reactions constitute a stringent test, because a constant bias for nitro compounds could satisfy one of them but not both.

One released model, a member of the AIMNet2 family, illustrates the problem. It reproduced the direction of the remote effect for all seven Diels–Alder bridges, but predicted the opposite direction for nine of the ten ester bridges (Figure 1c,d, open symbols). When the substituted benzene was detached and placed 100 Å from the reacting molecules, the same model still changed the ester barrier by +0.98 kcal/mol (Figure 1e), which is close in magnitude to the genuine effect through a biphenyl bridge.

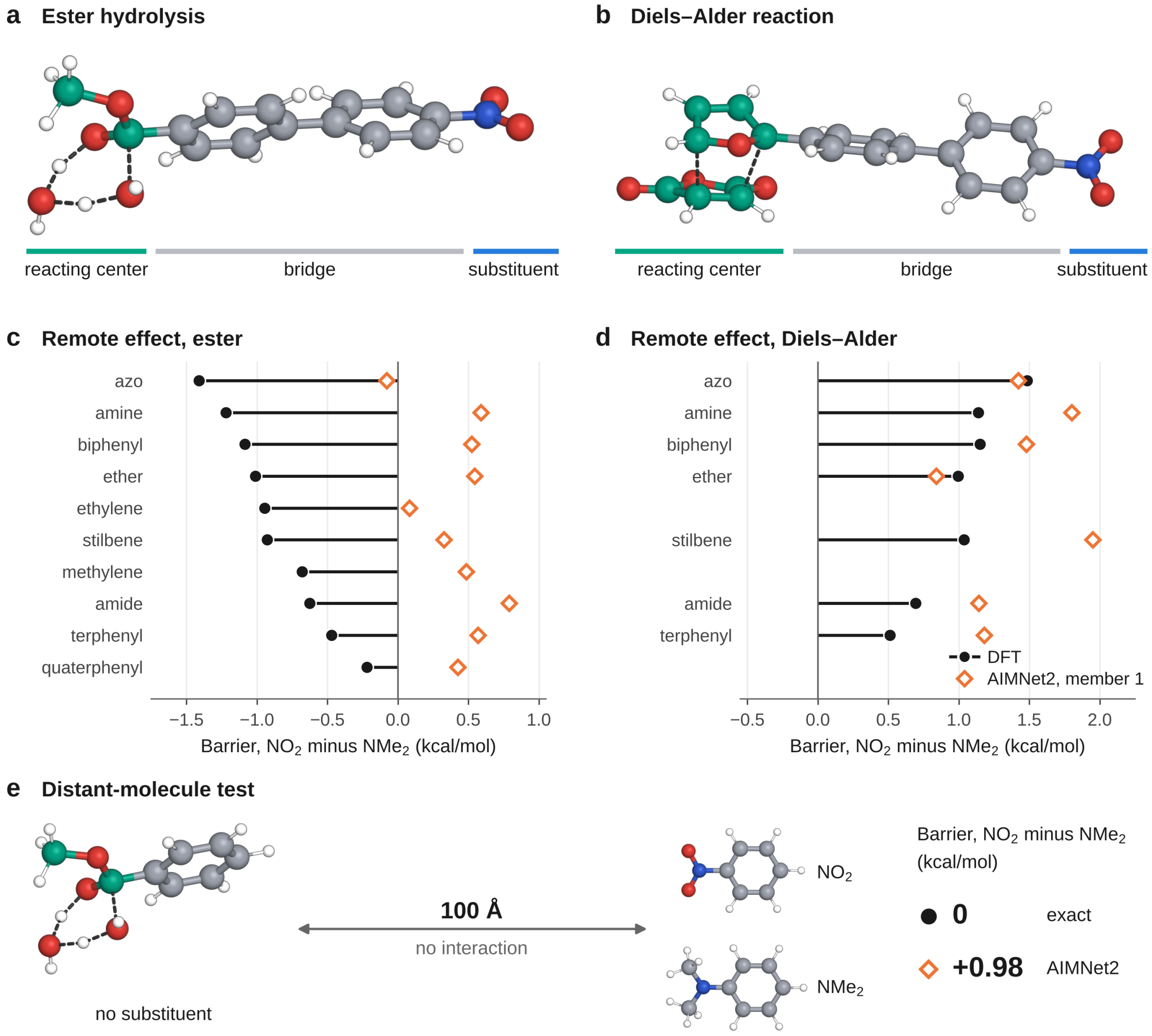

**Figure 1.** Reactions, remote substituent effects and the distant-molecule test. (a, b) Transition structures of ester hydrolysis and of the endo Diels–Alder reaction with a biphenyl bridge and a nitro substituent. Carbon atoms of the reacting center are shown in green, other carbon atoms in gray, oxygen in red, nitrogen in blue and hydrogen in white. Dashed lines mark bonds that form or break. (c, d) Difference between the barriers of the $NO_2$ and $NMe_2$ derivatives for each bridge, from DFT (filled circles) and from one released model, AIMNet2 member 1 (open diamonds). (e) Distant-molecule test for the ester reaction with nitrobenzene or N,N-dimethylaniline at 100 Å, with the exact result and the result of the same model.

## A Molecule 100 Å Away Changes the Computed Barrier

Is this behavior a peculiarity of one model or a general property? Two neutral molecules separated by 100 Å do not influence each other to any chemically relevant extent. The test thus has a known answer, namely zero, and requires neither experiment nor quantum chemical reference. We applied it to 24 released models. They comprise three groups of four AIMNet2 models each,[7,15,20] three sizes of MACE-POLAR,[21] three versions of AceFF,[22] two MACE models without a charge correction,[8,23,24] two DPA4 models[25] and two versions of OrbMol, which are built on the Orb architecture.[26,27]

The false effect of the twelve AIMNet2 models did not decay with distance (Figure 2a). Between 100 and 200 Å it changed by less than 0.02 kcal/mol in every case, whereas any physical interaction between neutral molecules would have vanished long before. Such a signal cannot be transmitted through space or through bonds, but is consistent with the global charge correction, in which the surplus charge is shared by all atoms of the system regardless of their location. The charge that passed between the distant molecule and the ester was at most 0.15 electrons and was below 0.06 electrons in eight of the twelve models (Figure S3, Table S5). One of these eight nevertheless altered the barrier by 1.07 kcal/mol, so that a small and easily overlooked transfer of charge is sufficient to affect a predicted reactivity.

The architecture of the models determines where the effect occurs (Figure 2b, Table 1). From the published equations, we predicted beforehand that MACE-OFF23, MACE-OMOL and the two DPA4 models, which contain no sum over the entire system, would return exactly zero. This was confirmed for both reactions, in agreement with the additive energies reported for MACE-OMOL and DPA4-Plus with neutral molecules.[17] The two earlier AceFF versions behaved in the same way. The remaining 18 models either correct charges globally or, in the case of the original OrbMol, average atomic features over the whole system. Their false effects ranged from −1.60 to +1.23 kcal/mol for the ester and from −1.93 to +0.85 kcal/mol for the Diels–Alder reaction, and can thus exceed the genuine remote effects. A global correction permits a false effect but does not determine its size, since OrbMol-v2 returned only −0.14 kcal/mol for the ester and a value below 0.01 kcal/mol for the Diels–Alder reaction. Members of the same family, which differ only in the random start of the training, produced false effects of different size and even of opposite sign, so that the effect does not represent learned chemistry.

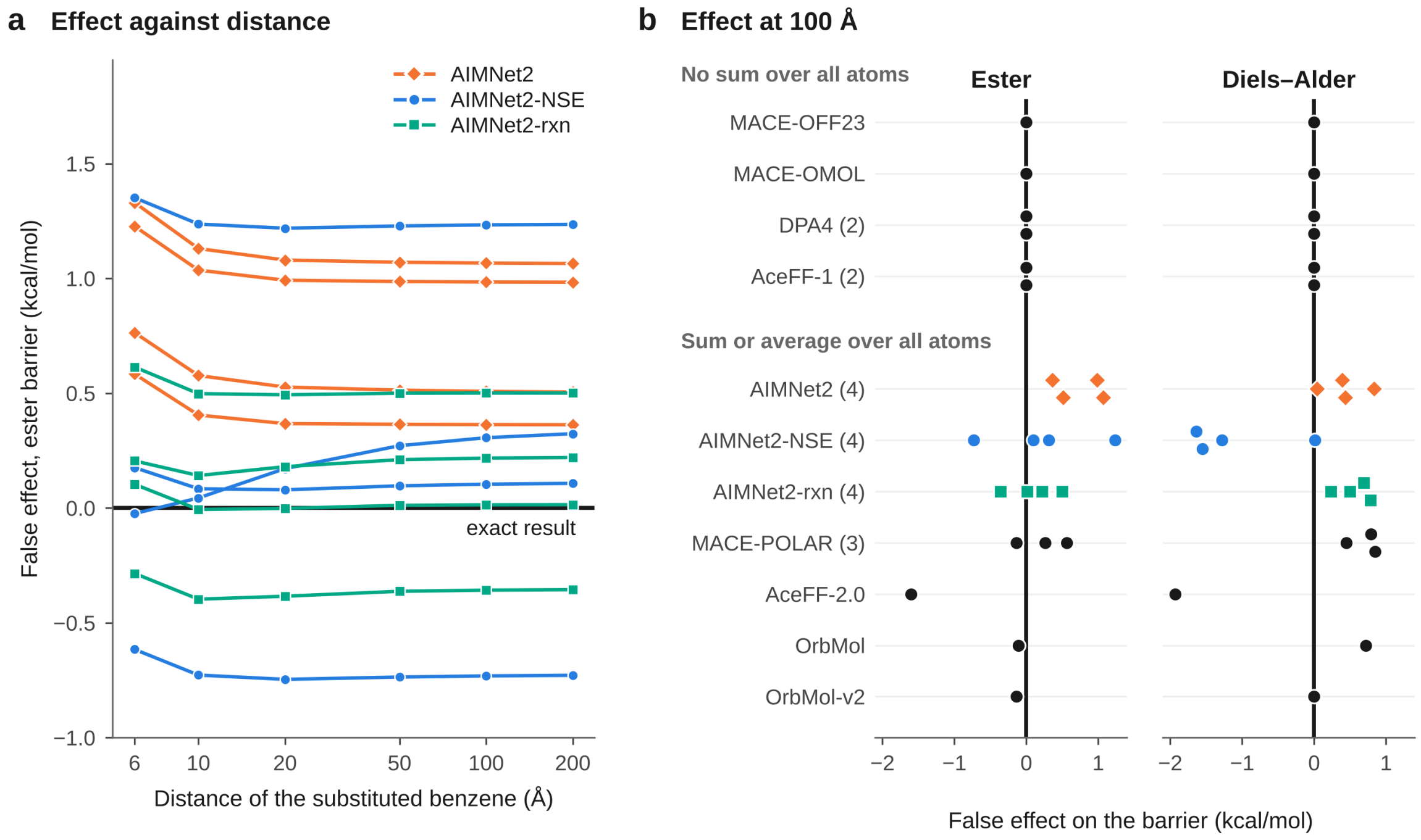

**Figure 2.** Effect of a substituted benzene on the barrier of a distant reaction. (a) Difference between the ester barriers computed in the presence of nitrobenzene and N,N-dimethylaniline as a function of their distance for twelve AIMNet2 models. The black line marks the exact result. (b) The same quantity at 100 Å for 24 models and both reactions. Each symbol represents one model, coinciding symbols are displaced vertically, and numbers in parentheses give the number of models per family.

**Table 1. False Effect of a Distant Molecule and Errors for Real Remote Substituents**[a]

| Model | Ester: false effect | Ester: mean error | Ester: wrong direction | Diels–Alder: false effect | Diels–Alder: mean error | Diels–Alder: wrong direction |
| --- | --- | --- | --- | --- | --- | --- |
| MACE-OFF23 | 0.00 | +0.56 | 1/10 | 0.00 | −1.02 | 6/7 |
| MACE-OMOL | 0.00 | +0.32 | 0/10 | 0.00 | +0.05 | 0/7 |
| DPA4-Air | 0.00 | +0.14 | 0/10 | 0.00 | +0.21 | 0/7 |
| DPA4-Plus | 0.00 | +0.13 | 0/10 | 0.00 | +0.26 | 0/7 |
| AceFF-1.0 | 0.00 | +0.79 | 0/10 | 0.00 | −0.93 | 0/7 |
| AceFF-1.1 | 0.00 | +0.80 | 0/10 | 0.00 | −0.94 | 1/7 |
| AceFF-2.0 | −1.60 | −1.79 | 0/10 | −1.93 | −2.85 | 7/7 |
| OrbMol | −0.11 | +0.05 | 0/10 | +0.72 | +0.55 | 0/7 |
| OrbMol-v2 | −0.14 | +0.10 | 0/10 | 0.00 | −0.02 | 0/7 |
| MACE-POLAR-S | +0.56 | +0.87 | 5/10 | +0.79 | +0.34 | 0/7 |
| MACE-POLAR-M | −0.14 | +0.05 | 0/10 | +0.85 | +0.52 | 0/7 |
| MACE-POLAR-L | +0.26 | +0.42 | 1/10 | +0.45 | +0.35 | 0/7 |
| AIMNet2 0 | +0.36 | +0.28 | 0/10 | +0.83 | +0.54 | 0/7 |
| AIMNet2 1 | +0.98 | +1.28 | 9/10 | +0.43 | +0.40 | 0/7 |
| AIMNet2 2 | +1.07 | +1.22 | 9/10 | +0.39 | +0.47 | 0/7 |
| AIMNet2 3 | +0.51 | +0.89 | 8/10 | +0.04 | +0.22 | 0/7 |
| AIMNet2-NSE 0 | +1.23 | +1.59 | 9/10 | −1.55 | −0.54 | 0/7 |
| AIMNet2-NSE 1 | +0.10 | +0.58 | 2/10 | +0.01 | −0.14 | 0/7 |
| AIMNet2-NSE 2 | +0.31 | +0.22 | 0/10 | −1.28 | −0.33 | 0/7 |
| AIMNet2-NSE 3 | −0.73 | −0.11 | 0/10 | −1.64 | −0.29 | 0/7 |
| AIMNet2-rxn 0 | +0.01 | +0.11 | 0/10 | +0.23 | +0.56 | 0/7 |
| AIMNet2-rxn 1 | +0.22 | +0.64 | 1/10 | +0.69 | +0.58 | 0/7 |
| AIMNet2-rxn 2 | +0.50 | +1.11 | 9/10 | +0.50 | +0.51 | 0/7 |
| AIMNet2-rxn 3 | −0.36 | +0.06 | 0/10 | +0.78 | +1.10 | 0/7 |

[a] All energies are differences between the $NO_2$ and $NMe_2$ derivatives in kcal/mol. The false effect was determined with the substituted benzene at 100 Å. The first six models contain no sum over all atoms. Wrong direction gives the number of bridges for which the sign of the effect is opposite to that of DFT. The mean error is model minus DFT, averaged over ten (ester) or seven (Diels–Alder) remote bridges, for which the mean DFT values are −0.86 and +1.00 kcal/mol.

## The False Effect Tracks the Direction of Errors for Real Substituents

A false effect at 100 Å would be harmless if it remained confined to distant molecules. We therefore compared it with the mean signed error of each model, that is, the direction in which it deviates from DFT, for real substituents attached through a bridge (Figure S2). The two quantities were closely related for the ester (r = 0.92, 24 models, Figure 3a) and moderately related for the Diels–Alder reaction (r = 0.73, Figure 3b). With one average per family, since members of a family are not independent of each other, the values were 0.90 and 0.69 for ten families. AceFF-2.0, the model with the largest false effect, contributes substantially to these values, and without it the correlations decreased to 0.86 and 0.60 (Table S6). The relation concerns the direction of the errors rather than their size. Between the magnitude of the false effect and the mean absolute error, the correlation was 0.81 for the ester but only 0.45 for the Diels–Alder reaction, and in the latter case it vanished without AceFF-2.0. A large false effect hence reveals an inconsistency of a model but does not rank the models by accuracy.

The relation has a direct consequence for the direction of a predicted trend. From the AIMNet2 models alone, and before the test was applied to the other families, we had set a limit of 0.5 kcal/mol for the ester (Section S6 of the Supporting Information). All five AIMNet2 models at or above this limit predicted the wrong direction for eight or nine of the ten bridges, whereas the seven models below it failed for at most two. Among the other families, only MACE-POLAR-S exceeded the limit, with +0.56 kcal/mol, and it failed for five of the ten bridges, so that the expected failure for most bridges was not confirmed in this single additional case. AceFF-2.0 deviates in the opposite direction. It exaggerated the genuine trend of the ester threefold and, consistently, inverted the trend of all seven Diels–Alder bridges.

However, a false effect of zero does not guarantee a correct answer. MACE-OFF23 and the two earlier AceFF models cannot transmit a signal between distant molecules, but they also transmitted little through the bridge. The average remote effect in AceFF-1.0 and 1.1 was close to zero for both reactions, and MACE-OFF23 inverted six of seven Diels–Alder trends of small magnitude. Such models are short-sighted rather than misled. In contrast, MACE-OMOL and both DPA4 models returned no false effect and reproduced the direction of all 17 trends. Learned potentials can hence fail in two distinct ways, and the distant-molecule test detects only one of them.

The relation also has a limit in chemistry. For the hydration of aldehydes, a third reaction with three remote bridges, the false effect was unrelated to the error (r = 0.07, Figure 3c, Table S4) and is apparently not the dominant source of error. The test therefore indicates a risk for a given reaction and does not replace a comparison with reference data. The number of wrong directions also depends on the geometry. For the fully relaxed biphenyl ester, two of the twelve AIMNet2 models predicted the wrong direction, compared with five for the fixed reacting center, although their mean remote effect of −0.30 kcal/mol was still only one third of the DFT value of −0.87 kcal/mol (Table S12).

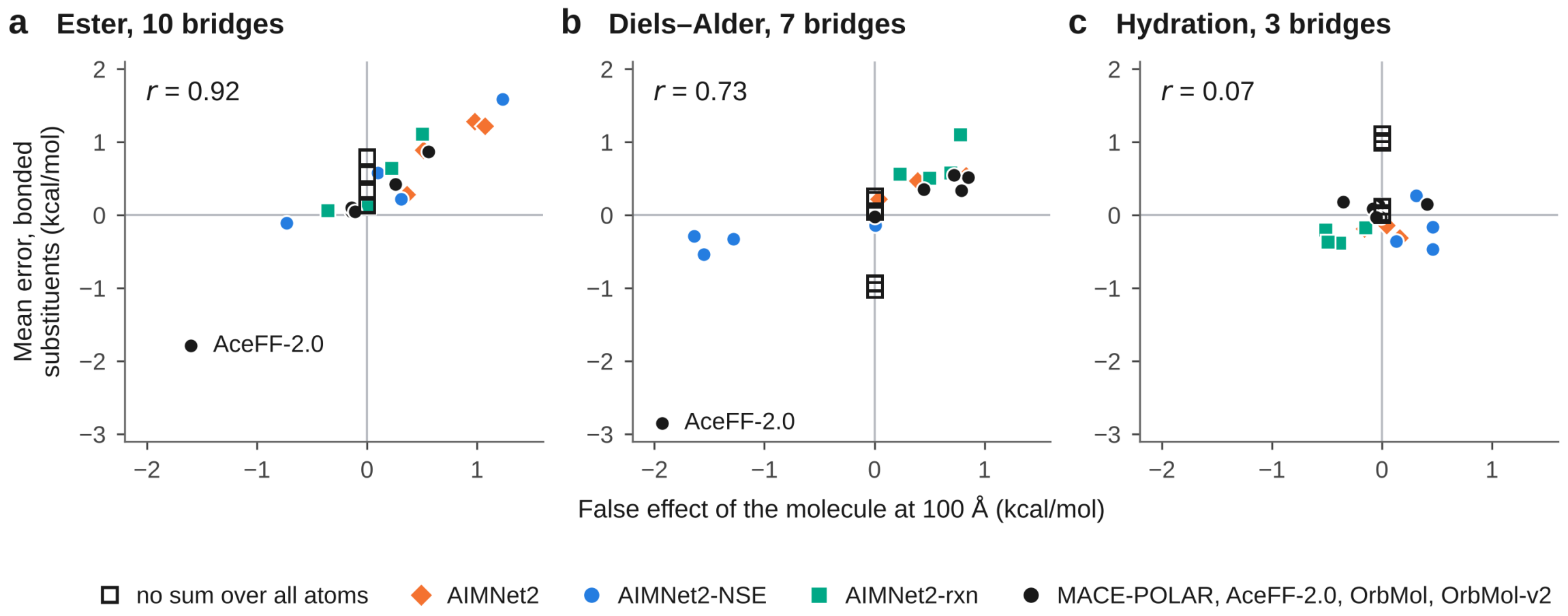

**Figure 3.** Error for real remote substituents against the false effect of a distant molecule. (a) Ester hydrolysis, (b) endo Diels–Alder reaction and (c) aldehyde hydration. Each symbol represents one released model. The vertical axis shows model minus DFT for the difference between the $NO_2$ and $NMe_2$ derivatives, averaged over the number of remote bridges given above each panel. Pearson correlation coefficients (r) refer to all 24 models.

## Measured Rates Contradict the Models with a Large False Effect

For the biphenyl ester, the same substituent effects have also been measured. Ananthakrishnanadar and Kannan determined the rate constants for the alkaline hydrolysis of methyl 4′-substituted biphenyl-4-carboxylates in aqueous methanol.[19] Expressed as differences in activation free energy relative to the unsubstituted ester, the measured effects of OMe, CN and $NO_2$ are +0.21, −0.50 and −0.58 kcal/mol, and the corresponding DFT values are +0.17, −0.54 and −0.61 kcal/mol (Figure 4a, Table S15). The close numerical agreement is partly fortuitous, because hydroxide in solution was the nucleophile in the experiments, whereas the calculations describe the addition of water in the gas phase. The direction and the order of the substituents, however, are established by experiment and do not depend on the choice of a density functional.

All five AIMNet2 models with a false effect of at least 0.5 kcal/mol contradicted the measured trend. They predicted a barrier that was higher for $NO_2$ than for OMe by 0.09 to 0.57 kcal/mol, whereas the measured barrier is lower by 0.79 kcal/mol. Among the remaining 19 models, only one predicted the wrong direction. Over all 24 models, the predicted difference between $NO_2$ and OMe increased with the false effect ($r = 0.85$, Figure 4b). In contrast, MACE-POLAR-M, OrbMol, OrbMol-v2 and both DPA4 models reproduced the measured effects within 0.04 kcal/mol on average. This comparison was not part of the analysis plan and was made after the results of all models were known.

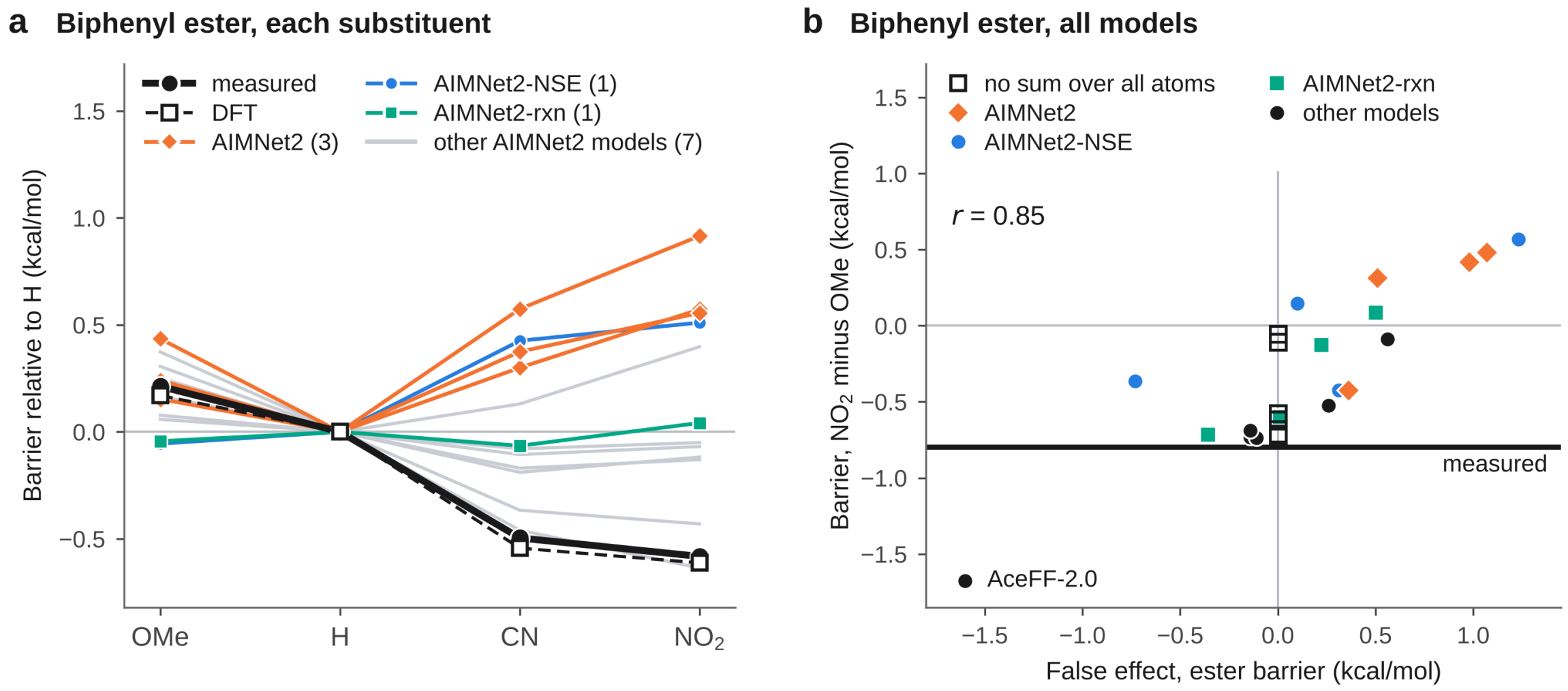

**Figure 4.** Comparison with measured rate constants for the biphenyl ester. (a) Barrier relative to X = H from rate constants at 30 °C, from DFT and from the twelve AIMNet2 models. Colored lines show the five models with a false effect of at least 0.5 kcal/mol, with their number per family in parentheses, and gray lines the other seven. (b) Difference between the barriers of the $NO_2$ and OMe derivatives against the false effect for all 24 models. The black line marks the measured value, and r is the Pearson correlation coefficient.

## Training on Correct Barriers Can Reinforce the False Path

When a model fails for a class of molecules, the common remedy is to continue its training with reference data for that class. We asked whether this also restores the correct cause of the effect. The twelve AIMNet2 models were trained further on DFT energies of substituted aldehyde hydrations and ester barriers, with the requirement that the reactions of the unsubstituted compounds remain unchanged, and each of three conjugated bridges was withheld in turn for evaluation. The mean error for the withheld bridges decreased from 0.31 to 0.15 kcal/mol (Figure 5b, Table S8), and for seven additional bridges that had not been used at any stage, no model predicted the wrong direction, compared with 33 of 84 predictions before training (Figure 5d, Tables 2 and S9).

The distant-molecule test led to a different conclusion. After training, the substituted benzene at 100 Å changed the ester barrier by −0.61 kcal/mol on average, and the change was negative in all 36 trained models, whereas it had been positive on average before, and its mean size increased from 0.53 to 0.61 kcal/mol (Figure 5c). This suggests that the training reduced the error partly by adjusting the signal that travels through the global charge correction, which the improved barriers alone would not have revealed. To examine whether the improvement required the false path, we added the condition that a distant molecule must not affect the reaction. This reduced the average false effect to −0.03 kcal/mol and its mean size to 0.12 kcal/mol, with nearly unchanged accuracy for withheld bridges. However, the condition only constrains the kinds of molecules shown during training, and larger distant molecules such as substituted stilbenes still changed the ester barrier by 0.17 kcal/mol on average and by up to 0.72 kcal/mol (Table S11).

We therefore modified the origin of the effect. In the released models, the surplus charge of one atom is distributed over the whole system. In the modified version, it is given predominantly to neighboring atoms, with a weight that decreases exponentially over a length of 4 Å, a value fixed before any result was obtained (Figure 5a). The total charge remains exact, and an infinite length recovers the released model. The size of the false effect then remained below 0.001 kcal/mol in all tests with neutral molecules. The modification by itself did not correct the trends, since the released models had been trained with the global correction (Figure S4), and it increased the mean error for the Diels–Alder reaction from 0.25 to 0.37 kcal/mol (Table S10). In combination with the same DFT data, however, the error for withheld bridges decreased to 0.13 kcal/mol and all 252 predictions for the seven new bridges had the correct direction. For the biphenyl ester, which had been withheld from training, the mean deviation from the measured effects decreased from 0.46 to 0.14 kcal/mol, and all 36 trained models reproduced the measured direction, compared with six of twelve before training and 33 of 36 after training with the global correction (Table S15).

Two controls define what this result shows. When the DFT energies were assigned to the wrong substituents, the error for the withheld biphenyl bridge was 0.59 instead of 0.16 kcal/mol (Table S8). Although this control also omitted the terms that preserve the released reaction energies, it indicates that the improvement depends on the chemical information in the data. On the other hand, for the seven new bridges the local version was no more accurate than training on DFT data alone, with an error of 0.22 kcal/mol in both cases. Since the two versions were trained with separate schedules, they represent complete training protocols rather than an isolated change of the charge correction. The benefit of the local correction thus lies in the path by which the answer is obtained and not in a smaller error for the reaction used in training.

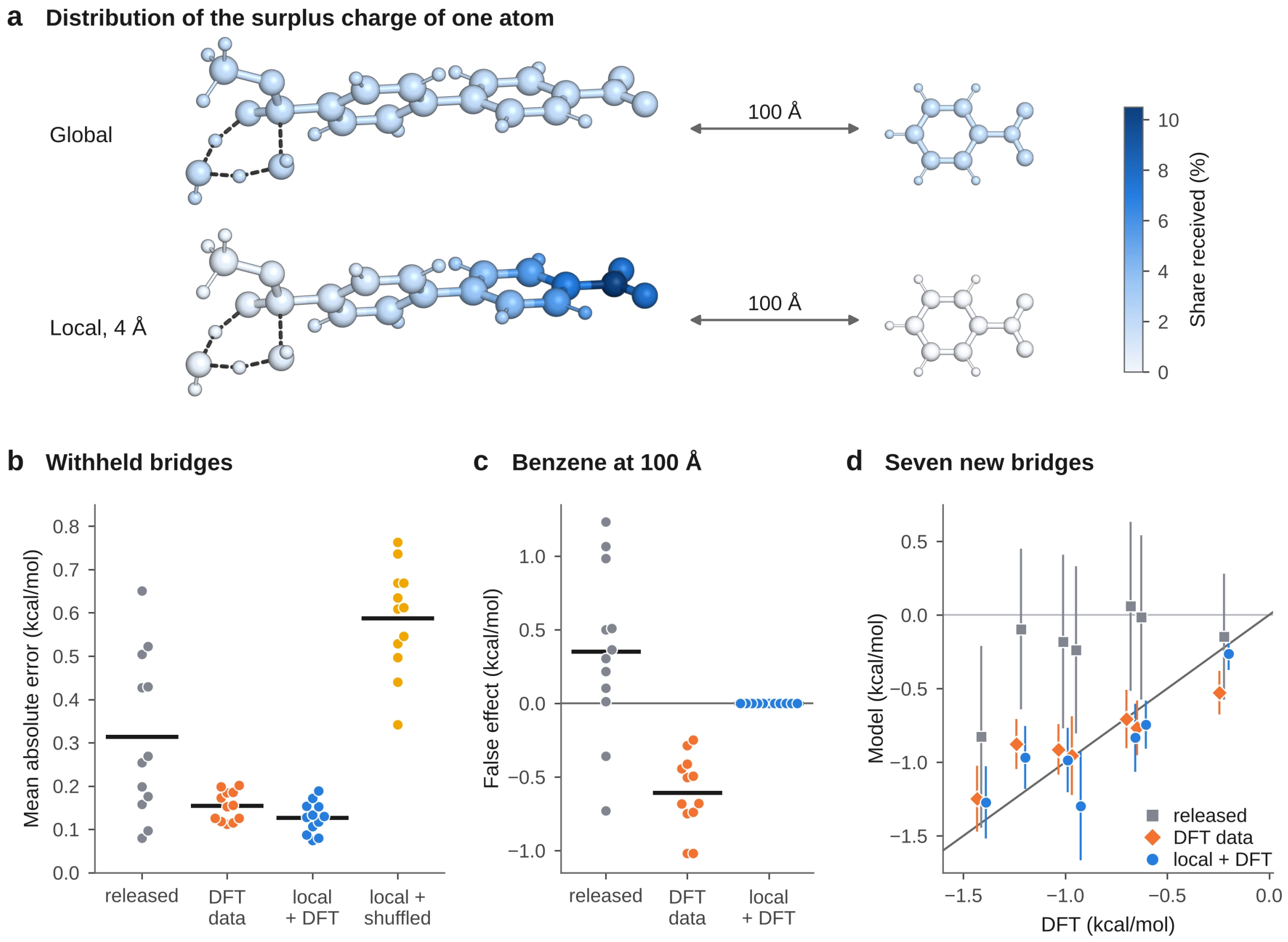

**Figure 5.** Further training of twelve AIMNet2 models with the global and the local charge correction. The label DFT data denotes training with the global correction, local + DFT training with the local correction, and local + shuffled the latter with permuted DFT energies. (a) Share of the surplus charge of the nitrogen atom in the ester transition structure received by each atom of this structure and of a distant nitrobenzene, for equal atomic weights and a length of 4 Å in the local version. (b) Mean absolute error of the substituent effects for bridges withheld from training. Each symbol is one model averaged over three training runs and over three withheld bridges (biphenyl only for shuffled DFT data), and horizontal lines are means. (c) Difference between the ester barriers in the presence of nitrobenzene and N,N-dimethylaniline at 100 Å. (d) $NO_2$ minus $NMe_2$ barrier difference for seven bridges not used in training. Symbols and vertical bars are means and standard deviations over the released or over all trained models, and the diagonal marks agreement with DFT.

## An Untrained Reaction Reveals the Difference

If the path matters, the difference should become apparent in a reaction that was absent from the training. The Diels–Alder reaction provides such a case, because its substituent effect has the opposite sign. For the difference between $NO_2$ and $NMe_2$, both versions had the same mean error of 0.22 kcal/mol for the seven new ester bridges, but not for the Diels–Alder reaction (Table 2). The globally corrected models deteriorated from 0.51 to 0.74 kcal/mol and predicted the wrong direction in 14 of 252 cases, whereas the locally corrected models had an error of 0.39 kcal/mol and the wrong direction in 2 of 252 cases. The effects of all four substituents relative to hydrogen gave the same order, with errors of 0.25 kcal/mol for the released, 0.35 kcal/mol for the globally corrected and 0.18 kcal/mol for the locally corrected models (Figure 6a, Table S10). By these two measures, the local version was more accurate than the global version for ten and eleven of the twelve models and improved six and eleven relative to the released models, so that the gain over the starting point depends on the measure (Figure S5). Training with the global correction also increased the mean size of the false effect on this reaction from 0.70 to 1.00 kcal/mol (Table S11). A signal adjusted to lower the ester barrier apparently did not adapt to a reaction in which the barrier should rise. The size of these differences was not predicted beforehand, and the azo bridge remained poorly described with 0.82 instead of 1.48 kcal/mol.

**Table 2. Effect of Further Training on Twelve AIMNet2 Models**[a]

| Quantity | Released | Distance condition only | DFT data only | DFT data and distance condition | DFT data and local correction |
| --- | --- | --- | --- | --- | --- |
| Ester, withheld bridges, error of four substituents relative to H | 0.31 | n.d. | 0.15 | 0.16 | 0.13 |
| Ester, new bridges, error of $NO_2$ minus $NMe_2$ | 0.74 | 0.64 | 0.22 | 0.28 | 0.22 |
| Ester, new bridges, wrong direction | 33/84 | 9/252 | 0/252 | 1/252 | 0/252 |
| Ester, false effect at 100 Å (mean size) | +0.35 (0.53) | +0.02 (0.02) | −0.61 (0.61) | −0.03 (0.12) | 0.00 (0.00) |
| Diels–Alder, error of $NO_2$ minus $NMe_2$ | 0.51 | 0.45 | 0.74 | 0.82 | 0.39 |
| Diels–Alder, error of four substituents relative to H | 0.25 | 0.22 | 0.35 | 0.36 | 0.18 |
| Ester (relaxed), full barrier | 1.7 | 3.1 | 4.0 | 2.9 | 2.0 |
| Diels–Alder endo, full barrier | 4.0 | 5.3 | 5.8 | 5.6 | 5.5 |
| Diels–Alder exo, full barrier | 4.6 | 5.5 | 5.3 | 6.0 | 5.5 |

[a] Values in kcal/mol. Errors are mean absolute deviations from DFT and the false effect is a signed mean. Each trained version comprises twelve models with three training runs each. n.d., not determined.

## A Correct Trend Does Not Ensure a Correct Barrier

Trends are differences in which many errors cancel, and we therefore also compared the full barriers with DFT (Figure 6b, Table 2). Here the local correction offered no advantage. The mean error for the relaxed ester was 2.0 kcal/mol, compared with 1.7 kcal/mol for the released models, and the errors for the two Diels–Alder barriers increased on average from 4.0 and 4.6 to 5.5 kcal/mol, although not in every model (Figure S6, Table S13). This cost must be weighed against the benefit in any application in which absolute barriers are required.

Indeed, none of our modified models was the best model in this study. MACE-OMOL, which has no path between distant molecules, reproduced the substituent effects of the Diels–Alder reaction with an error of 0.06 kcal/mol and the full barriers of both reactions within 0.5 to 1.3 kcal/mol. OrbMol-v2 was accurate for both trends, with errors of 0.10 and 0.04 kcal/mol in the difference between $NO_2$ and $NMe_2$. The medium MACE-POLAR model was, together with OrbMol, the most accurate for the ester trends, although it exhibits a false effect of 0.85 kcal/mol for the Diels–Alder reaction and overestimates the corresponding trend by about one half. Repairing a model is hence informative about the origin of its errors, whereas in practice the choice of a suitable model was more effective.

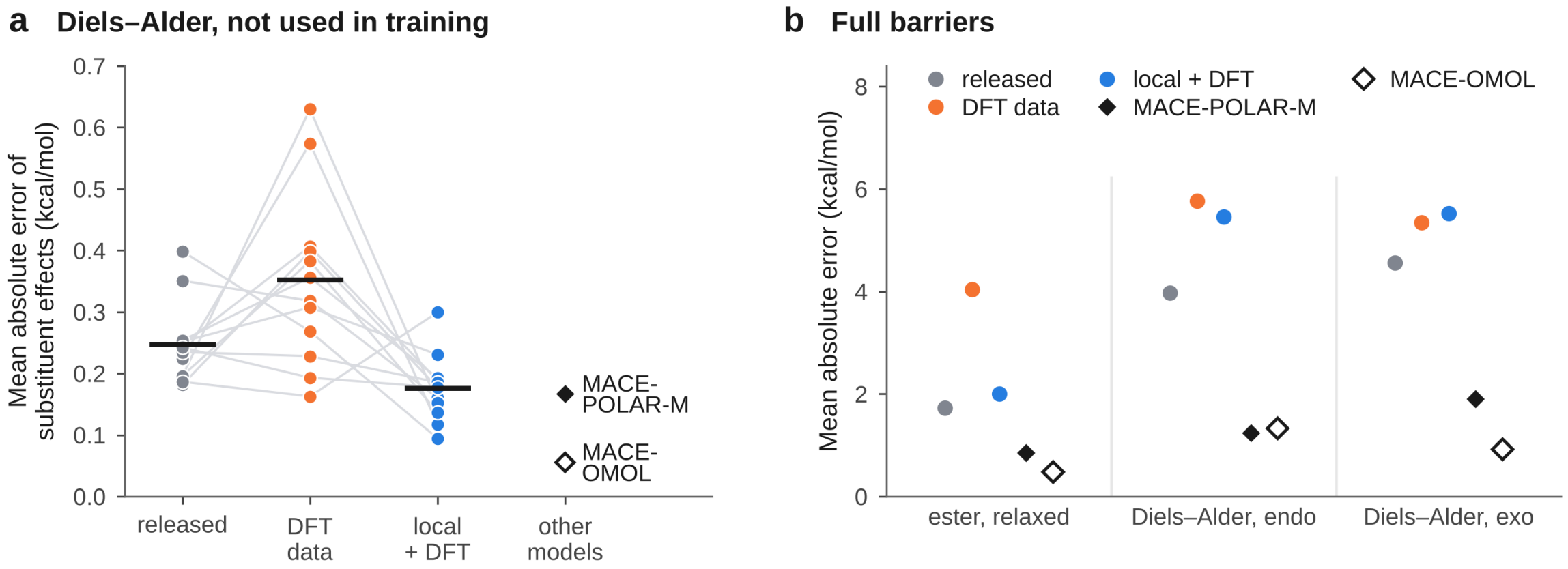

**Figure 6.** Transfer to a reaction not used in training and full barriers. Labels are defined in Figure 5. (a) Mean absolute error of the effects of four substituents relative to X = H for seven remote bridges in the endo Diels–Alder reaction. Gray lines connect the versions of one AIMNet2 model, horizontal lines are means over twelve models, and diamonds show two other models. (b) Mean absolute error of full barriers relative to DFT for the relaxed ester with a biphenyl bridge and for the unsubstituted Diels–Alder reaction. Circles are means over twelve AIMNet2 models, and diamonds represent single models.

# Discussion

The results reveal that learned potentials can assign an influence to a remote substituent that does not pass through the molecule. In the AIMNet2 models, the global charge correction is the origin of this influence, because replacing it by a local version reduced the false effect to below 0.001 kcal/mol while all other parts of the model were retained. MACE-POLAR, AceFF-2.0 and OrbMol-v2 contain comparable corrections and the original OrbMol averages over all atoms, so that a similar origin is plausible but was not tested by modification.

That charge can pass between distant molecules in such models was established by Geng and Cao, who also demonstrated, for a model constructed for this purpose, that the resulting energy errors persist after training on additional data.[17] For most pairs of neutral molecules, these errors were small in absolute terms, but a few tenths of a kcal/mol already matter when trends of about 1 kcal/mol are compared. Their solution, an integer charge for each separate molecule, is effective for well-separated species but cannot act within a single molecule that contains both substituent and reacting center. Our results extend their observation in two respects. First, the artifact is not limited to separated molecules, since its magnitude is related to the error for substituents that are connected through bonds. We also attempted to isolate this contribution within the bonded molecules. For the ester, it followed the false effect ($r = 0.95$), but its size depended on the chosen reference, and the criteria set beforehand were not met (Section S9 and Table S16 of the Supporting Information). Second, a model can be trained to use the artifact, in which case the predictions improve for the reaction in the training data and deteriorate for another. This behavior corresponds to shortcut learning as described for other neural networks,[18] and it is difficult to recognize from average errors alone. Hänseroth and Dreßler observed a related case for a solid, in which further training gave the lowest force error but introduced an interaction that did not decay with distance.[10]

That the transfer of charge should decrease with distance has long been recognized for fluctuating-charge models, for which Chen and Martínez introduced a formulation that avoids spurious transfer between separated fragments.[28] The present correction applies the same principle to a trained potential, but it is not a universal solution. A length of 4 Å suppresses the false path but may also suppress genuine redistribution of charge over long conjugated systems, and we observed that a length of 8 Å led to wrong directions for some of the new bridges (Figure S4, Table S9). Knoll et al. recently demonstrated for conjugated carbon chains that both short-range models and models with charge equilibration can miss such electronic effects,[11] which resembles the behavior of the short-sighted models identified here. Moreover, the correction was introduced into models trained with the global version, which may explain part of the cost for the absolute barriers, and training with a local correction from the beginning remains to be examined.

Several limitations should be considered. The study is restricted to neutral molecules in the gas phase and to electronic energies. Preliminary calculations for acidities showed considerably larger false effects, which none of our training procedures removed for all distant molecules and which increased strongly with the local correction (Table S14), so that the modified models should not be applied to ions. The geometry of the reacting center was fixed in most calculations, and the number of wrong directions was smaller for the relaxed ester. The relation between false effect and error was found for two reactions but not for aldehyde hydration, and its validity for a further reaction cannot be assumed. The test also does not distinguish whether a genuine effect is transmitted through bonds or through space. Finally, not all models were trained at the level of our DFT reference, and the measured rate constants, which were available only for the biphenyl ester in solution with hydroxide, support the direction and the approximate size of the effects but do not represent a quantitative validation.

For the practicing chemist, these results suggest two checks. The distant-molecule test requires only a few energy evaluations, and a result that differs appreciably from zero indicates that trends across a series of substituents should not be trusted without further evidence. Since a short-sighted model passes this test, a substituent placed directly on the reacting ring and one placed behind a bridge must also produce effects of reasonable size and direction. The program provided with this work performs both checks for reactions of neutral closed-shell molecules and requires only the structures of the reactant and the transition structure and a model with an ASE interface. Where differences of less than 1 kcal/mol matter, DFT energies calculated for a few representative structures remain advisable, in agreement with the improvement reported for selectivity predictions when DFT energies were combined with structures from learned potentials.[9]

# Conclusion

We asked whether the effect of a remote substituent predicted by a learned potential travels through the molecule. For many current models the answer is only partly affirmative. Models that balance charge over the entire system allow a substituent to influence a barrier without any connection to the reacting center, and for the ester and Diels–Alder reactions studied here this false influence is related to the error for real substituents. Five models in which it was large for the ester contradicted the trend established by measured rate constants. In the AIMNet2 models, a local charge correction closed this path and, in combination with further training, improved the trends of both reactions but not the absolute barriers. A suitable model must satisfy two conditions, namely that a distant molecule has no influence and that a connected substituent has the correct one.

These conclusions hold for neutral molecules, two reactions and largely fixed geometries, and aldehyde hydration shows that the distant-molecule test cannot replace reference data. For users, the next step is to apply the test to the model and the reaction of interest before a trend is interpreted. For developers, it is to train a potential with a local charge correction from the beginning and to report the distant-molecule result together with the average error, because models whose predicted trends had improved for one reaction still responded to a molecule 100 Å away.

# Methods

## Reactions and Structures

The ester barrier was calculated as the energy of the transition structure minus the energies of the methyl ester and of the water dimer. The Diels–Alder barrier was calculated relative to the separated 2-arylfuran and maleic anhydride, and the hydration energy of the aldehydes relative to the aldehyde and water. The bridges between substituent and reacting center were biphenyl, stilbene, terphenyl, quaterphenyl, and two rings connected by $CH_2$, $CH_2CH_2$, O, NH, C(O)NH or N=N. Quaterphenyl, $CH_2$ and $CH_2CH_2$ were used for the ester only. Structures of the substituted aryl groups were optimized with GFN2-xTB,[29] and the conformation was matched across the substituents of each series. The geometry of the reacting center was taken from the unsubstituted compound and kept fixed, so that differences between substituents reflect their electronic influence. The two Diels–Alder transition structures were optimized with DFT. Each possesses one imaginary mode (567.7i $cm^{-1}$ for endo and 527.3i $cm^{-1}$ for exo) and is connected to the reactants and the product. For the biphenyl ester with $NMe_2$, H and $NO_2$, transition structures and reactants were in addition fully optimized with DFT. Each of these transition structures has one imaginary mode (1545i to 1552i $cm^{-1}$) and connects the reactant complex with the tetrahedral intermediate. All energies are electronic energies in the gas phase without zero-point, thermal or solvent contributions.

## Density Functional Theory

Reference energies were calculated with ORCA 6.1.0[30] at the ωB97M-D3(BJ)/def2-TZVPP level[31–34] using the RIJCOSX approximation,[35] the def2/J auxiliary basis, TightSCF convergence and the DEFGRID3 integration grid. The ωB97M-V functional[31] with the same basis set served as second reference.

## Learned Potentials

The four released members of AIMNet2 (ωB97M-D3),[15] AIMNet2-NSE[20] and AIMNet2-rxn[7] were evaluated with aimnet 0.2.6. MACE-POLAR-1 in three sizes,[21] MACE-OMOL-0 (extra large)[8,23] and MACE-OFF23 (large)[24] were evaluated with mace-torch 0.3.17, AceFF-1.0, 1.1 and 2.0[22] with torchmd-net 3.1.1, DPA4-Air and DPA4-Plus[25] with deepmd-kit 3.2.2, and the conservative OrbMol and OrbMol-v2 models[26,27] with orb-models 0.7.0. Structures were handled with ASE.[36] All molecules were treated as neutral singlets. Energies of both OrbMol models were averaged over 24 orientations because they are not exactly invariant to rotation. AIMNet2-rxn energies were computed without the additional D3 term. Its inclusion, calculated with dftd3 1.7.0 and the parameters of ωB97M-D3(BJ), changes the difference between $NO_2$ and $NMe_2$ in the ester and Diels–Alder series by at most 0.02 kcal/mol, whereas it lowers the full barriers by 4.6 (relaxed ester), 8.4 (endo) and 8.4 kcal/mol (exo). The term was therefore included in all full barriers reported here.

## Distant-Molecule Test

The reacting molecules carried no substituent. One substituted benzene, $C_6H_5X$, was added to the transition structure and to the reactant in the same relative position at a distance d, and both were evaluated as one system. The false effect is

$$\Delta_{far}(d) = \Delta E^{\ddagger}_{NO_2}(d) - \Delta E^{\ddagger}_{NMe_2}(d)$$

where the barrier on the right is calculated in the presence of the benzene bearing the indicated group. The distance was 100 Å unless stated otherwise, at which the interaction between neutral molecules is negligible at the reported precision. For the average over families, the three AIMNet2 series, MACE-POLAR, MACE-OMOL, MACE-OFF23, AceFF, DPA4, OrbMol and OrbMol-v2 were treated as ten families. The main quantity, the expected sign of its correlation with the error, the limit of 0.5 kcal/mol, and the expectation of a zero result for MACE-OFF23, MACE-OMOL and DPA4 were written down on 30 December 2026 (Section S6 of the Supporting Information), after the test had been applied to the AIMNet2 models and before it was applied to all other families. The substituent trends of MACE-OMOL and MACE-POLAR-M were already known at that time. Correlations restricted to subsets of the models were examined afterwards.

For the comparison with experiment, the substituent effects were obtained as $-RT \ln(k_X/k_H)$ from the second-order rate constants at 30 °C in 85% (w/w) methanol−water.[19]

## Local Charge Correction

In the released AIMNet2 models, the provisional charges of the atoms are corrected by distributing the difference to the total charge Q according to a learned atomic weight f:

$$q_k = q_k^0 + \frac{f_k}{\sum_m f_m} \left( Q - \sum_j q_j^0 \right)$$

In the local version, the provisional charge of each atom j is balanced by the atoms in its vicinity:

$$q_k = q_k^0 - \sum_j q_j^0 \; \frac{f_k \; e^{-r_{jk}/\lambda}}{\sum_m f_m \; e^{-r_{jm}/\lambda}} + \frac{f_k}{\sum_m f_m} \; Q$$

The length λ was fixed at 4 Å before training, and 2 and 8 Å were tested for comparison. For very large λ, the released models were recovered within 0.0003 kcal/mol. Since the last term distributes the total charge globally, the version is strictly local only for neutral systems.

## Further Training

All twelve AIMNet2 models were trained from their released weights with the Adam optimizer on DFT energies for the hydration of aldehydes and for the ester barrier. The loss contained the squared error of the energies, the squared error of substituent effects relative to one another (weight 10), and a term that kept the forces close to those of the released model (weight 1). A further term kept the reaction energies of the unsubstituted compounds at their released values (weight 1). For the eight models that support charged systems, the released acidities of short carboxylic acids were preserved in the same way. Constant offsets per element and per reaction were fitted together with the model. For each withheld bridge, the learning rate ($3 \times 10^{-5}$, $1 \times 10^{-4}$ or $3 \times 10^{-4}$) and the number of steps were selected on a second bridge (Table S7), and three runs with different random seeds were then performed. The learning rate followed a cosine schedule over at most 300 steps for the global and at most 400 steps for the local version. The distance condition penalized any change of a reaction energy caused by a distant substituted benzene (weight 10). In the control with shuffled data, the DFT reaction energies were permuted among the substituents of each series, and the terms that preserve released reaction energies and acidities were omitted. The seven additional bridges and the Diels–Alder reaction were used neither for training nor for the selection of settings.

# Associated Content

## Data Availability Statement

Structures, DFT energies, model outputs, training scripts, trained weights and the program for testing other reactions (check_reaction.py) are available at https://github.com/hbatebi/distant-molecule-test.

## Supporting Information

Definitions of the reactions and bridges, DFT results for all substituents and tests of the reference, results of each released model for each bridge, correlations for subsets of models, details and results of further training including the dependence on $\lambda$ and the full barriers, results for charged systems, the analysis plan, the comparison with measured rate constants, and the separation of the substituent effect in the AIMNet2 models. It is appended to this document. Cartesian coordinates and DFT energies of all structures are available in the repository.

# Author Information

## Corresponding Author

**Hossein Batebi** − Department of Physics, Freie Universität Berlin, 14195 Berlin, Germany; ORCID 0000-0002-0714-9700

Email: hbat@zedat.fu-berlin.de; Phone: +49 30 838 56129

## Notes

The author declares no competing financial interest.

# Acknowledgments

The author gratefully acknowledges the scientific support and HPC resources provided by the Erlangen National High Performance Computing Center (NHR@FAU) of the Friedrich-Alexander-Universität Erlangen-Nürnberg (FAU) under the NHR project c108cb. NHR funding is provided by federal and Bavarian state authorities. NHR@FAU hardware is partially funded by the German Research Foundation (DFG), 440719683.

## Declaration on the Use of Artificial Intelligence

Claude (Anthropic) was used during manuscript revision for language editing and to assist in drafting analysis scripts. All AI-assisted outputs were checked by the author, who takes full responsibility for the manuscript and analyses.

## Supporting Information

# A Distant Molecule Exposes Errors in the Reactivity Trends of Machine-Learned Interatomic Potentials

**Hossein Batebi***

Department of Physics, Freie Universität Berlin, Arnimallee 14, 14195 Berlin, Germany

## Contents

All energies are electronic energies in kcal/mol. DFT refers to ωB97M-D3(BJ)/def2-TZVPP unless stated otherwise. The false effect is the difference between the barriers computed in the presence of nitrobenzene and of *N*,*N*-dimethylaniline at a distance of 100 Å, as defined in the main text. The remote effect is the difference between the barriers of the $NO_2$ and $NMe_2$ derivatives with a bonded substituent.

## S1 Reactions and Bridges

Figure S1 defines the reactions and the bridges. The substituent X was $NMe_2$, OMe, H, CN or $NO_2$ and was attached in para position of the terminal ring. In the amide, the carbonyl group is connected to the ring that carries the reacting center and the nitrogen atom to the ring that carries X.

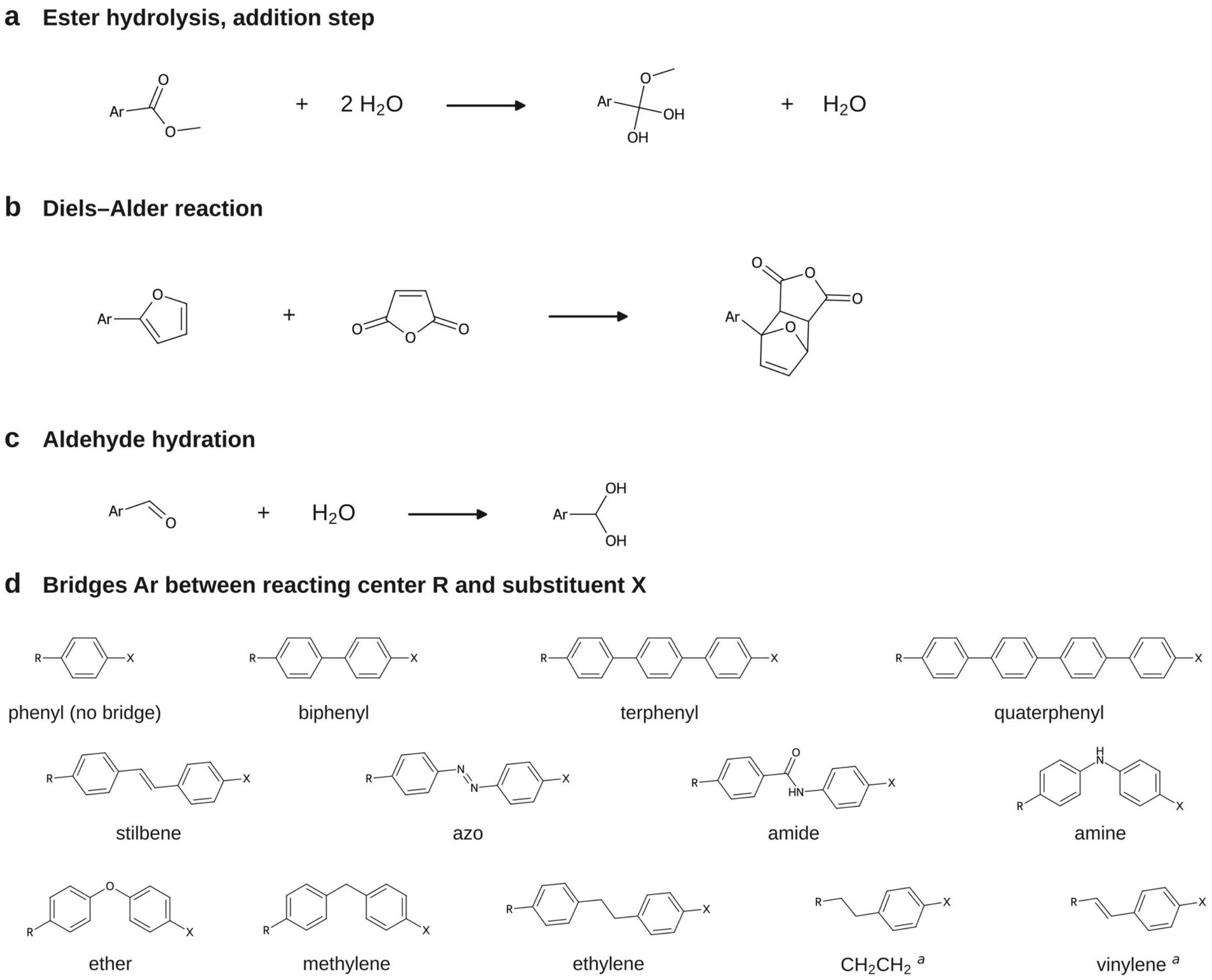

**Figure S1.** Reactions and bridges. (a) Addition step of the hydrolysis of methyl benzoates with two water molecules. (b) Diels–Alder reaction of 2-arylfurans with maleic anhydride. (c) Hydration of aldehydes. (d) Bridges Ar, with the reacting center R and the substituent X. Bridges marked with the letter a were used for the hydration of aldehydes only.

# S2 Density Functional Theory Results

**Table S1.** Barrier of ester hydrolysis relative to X = H, from DFT.

| Bridge | $NMe_2$ | OMe | H | CN | $NO_2$ | $NO_2$ minus $NMe_2$ |
|---|---|---|---|---|---|---|
| phenyl (no bridge)[a] | +0.75 | 0.00 | – | −2.14 | −2.42 | −3.17 |
| azo | +0.61 | +0.25 | 0.00 | −0.57 | −0.80 | −1.41 |
| amine | +0.45 | +0.18 | 0.00 | −0.63 | −0.77 | −1.22 |
| biphenyl | +0.47 | +0.17 | 0.00 | −0.54 | −0.61 | −1.09 |
| ether | +0.33 | +0.11 | 0.00 | −0.50 | −0.68 | −1.01 |
| ethylene | +0.28 | +0.13 | 0.00 | −0.58 | −0.67 | −0.95 |
| stilbene | +0.41 | +0.17 | 0.00 | −0.44 | −0.51 | −0.93 |
| methylene | +0.23 | +0.08 | 0.00 | −0.40 | −0.45 | −0.68 |
| amide | +0.22 | +0.09 | 0.00 | −0.35 | −0.41 | −0.63 |
| terphenyl | +0.19 | +0.07 | 0.00 | −0.26 | −0.28 | −0.47 |
| quaterphenyl | +0.07 | +0.02 | 0.00 | −0.13 | −0.15 | −0.22 |

[a] Values relative to X = OMe, from a separate series in which the reacting center is identical for all substituents (folder ester_direct_matched).

**Table S2.** Barrier of the Diels–Alder reaction and hydration energy of the aldehydes relative to X = H, from DFT.

| Bridge | $NMe_2$ | OMe | H | CN | $NO_2$ | $NO_2$ minus $NMe_2$ |
|---|---|---|---|---|---|---|
| phenyl (no bridge) | −1.16 | −0.57 | 0.00 | +1.42 | +1.67 | +2.82 |
| azo | −0.63 | −0.27 | 0.00 | +0.62 | +0.85 | +1.48 |

| Bridge | $NMe_2$ | OMe | H | CN | $NO_2$ | $NO_2$ minus $NMe_2$ |
| --- | --- | --- | --- | --- | --- | --- |
| biphenyl | −0.47 | −0.18 | 0.00 | +0.61 | +0.68 | +1.15 |
| amine | −0.40 | −0.14 | 0.00 | +0.60 | +0.73 | +1.14 |
| stilbene | −0.46 | −0.17 | 0.00 | +0.50 | +0.57 | +1.04 |
| ether | −0.33 | −0.09 | 0.00 | +0.50 | +0.67 | +0.99 |
| amide | −0.23 | −0.09 | 0.00 | +0.40 | +0.47 | +0.69 |
| terphenyl | −0.19 | −0.07 | 0.00 | +0.29 | +0.32 | +0.51 |
| exo, phenyl (no bridge) | −1.63 | −1.16 | 0.00 | +1.29 | +1.50 | +3.14 |
| exo, biphenyl | −0.39 | −0.16 | 0.00 | +0.41 | +0.46 | +0.85 |
| hydration, phenyl (no bridge) | +3.17 | +1.35 | 0.00 | −1.66 | −1.84 | −5.01 |
| hydration, $CH_2CH_2$ | −0.01 | −0.19 | 0.00 | +0.31 | +0.33 | +0.34 |
| hydration, vinylene | +1.95 | +0.84 | 0.00 | −1.26 | −1.31 | −3.26 |
| hydration, biphenyl | +0.93 | +0.23 | 0.00 | −0.68 | −0.69 | −1.63 |
| hydration, stilbene | +0.35 | +0.21 | 0.00 | −0.57 | −0.53 | −0.88 |
| hydration, terphenyl | +0.47 | +0.07 | 0.00 | −0.33 | −0.30 | −0.76 |

Rows without a label refer to the endo Diels–Alder reaction. The bridges biphenyl, stilbene and terphenyl of the hydration series are the three remote bridges used in Figure 3c and in Table S4.

**Table S3.** Tests of the DFT reference and properties of the optimized transition structures.

| Quantity | Value |
| --- | --- |
| Ester, phenyl, $NO_2$ minus $NMe_2$, ωB97M-D3(BJ) | −3.17 |
| Ester, phenyl, $NO_2$ minus $NMe_2$, ωB97M-V | −3.15 |
| Ester, biphenyl, $NO_2$ minus $NMe_2$, ωB97M-D3(BJ) | −1.09 |
| Ester, biphenyl, $NO_2$ minus $NMe_2$, ωB97M-V | −1.08 |
| Ester, biphenyl, $NO_2$ minus $NMe_2$, fully relaxed | −0.87 |
| Ester, biphenyl, X = H, barrier, fixed reacting center | 28.8 |
| Ester, biphenyl, X = H, barrier, fully relaxed | 27.9 |
| Ester, biphenyl, imaginary modes for $NMe_2$, H and $NO_2$ | 1545i, 1552i and 1546i $cm^{-1}$ |
| Diels–Alder, X = H, no bridge, endo barrier | 13.6 |
| Diels–Alder, X = H, no bridge, exo barrier | 14.8 |
| Diels–Alder, endo, imaginary mode and forming C–C bonds | 567.7i $cm^{-1}$; 1.98 and 2.18 Å |
| Diels–Alder, exo, imaginary mode and forming C–C bonds | 527.3i $cm^{-1}$; 1.95 and 2.30 Å |

For $NMe_2$ and $NO_2$, two conformers of the relaxed ester were optimized and gave the same remote effect. Optimizations started on both sides of each transition structure led to the reactants and to the tetrahedral intermediate (ester) or the cycloadduct (Diels–Alder).

# S3 Results of the Released Models

Figure S2 resolves the mean errors of Table 1 by bridge, and Table S4 contains the corresponding results for the hydration of aldehydes together with the mean absolute errors. Three further models, UMA-s-1.2.1, UMA-m-1.1 and eSEN-sm, were included in the plan but could not be evaluated because their weights were not accessible to us.

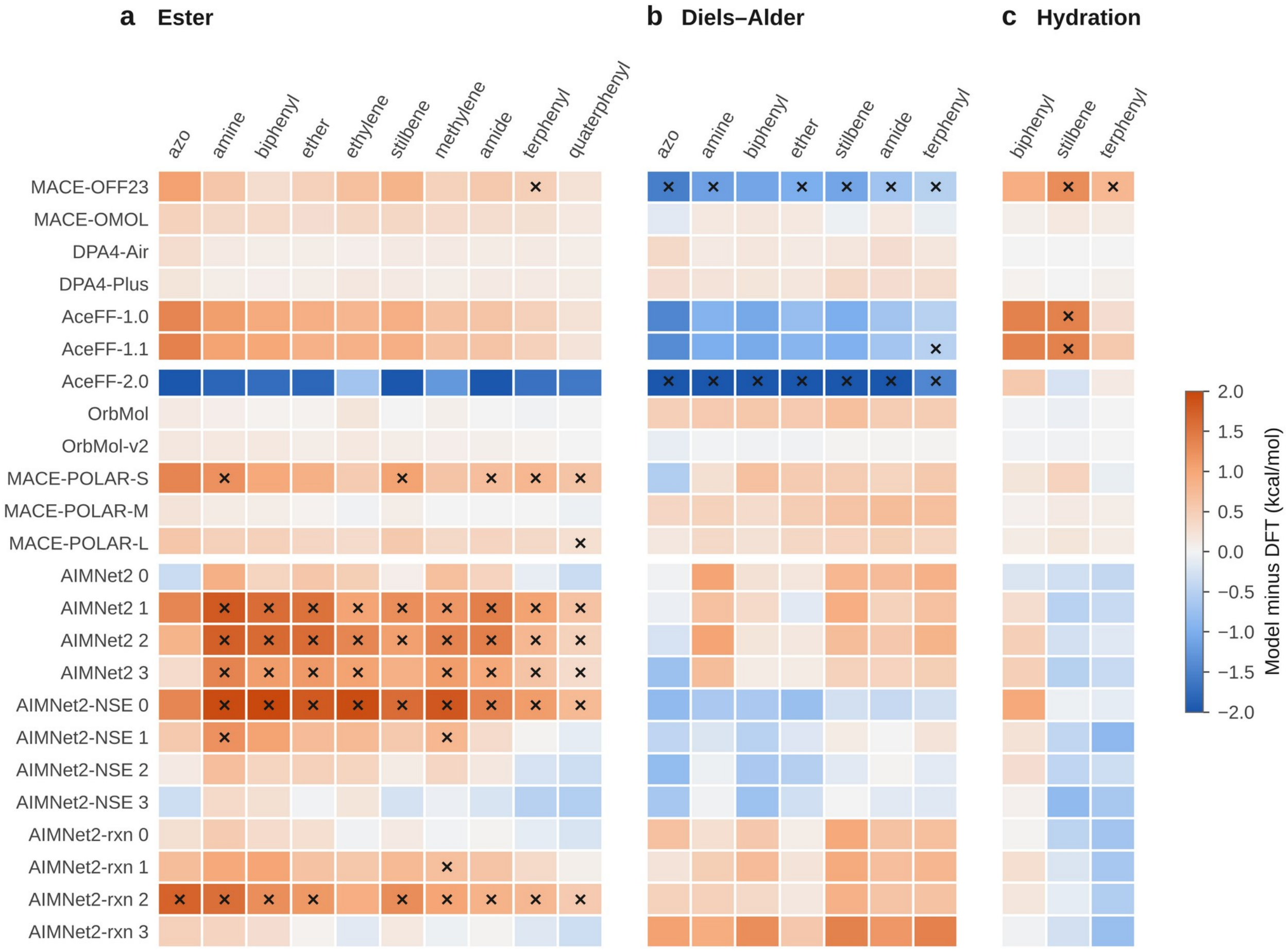

**Figure S2.** Error of the remote effect for each released model and bridge. (a) Ester hydrolysis, (b) endo Diels–Alder reaction and (c) aldehyde hydration. Colors show model minus DFT and are limited to ±2 kcal/mol. Crosses mark predictions with the wrong sign. The first group of models contains no sum over all atoms.

**Table S4.** False effect and errors for the hydration of aldehydes, and mean absolute errors for all three reactions.

| Model | Hydration: false effect | Hydration: mean error | Hydration: wrong direction | Hydration: absolute error | Ester: absolute error | Diels–Alder: absolute error |
| --- | --- | --- | --- | --- | --- | --- |
| MACE-OFF23 | 0.00 | +0.99 | 2/3 | 0.99 | 0.56 | 1.02 |
| MACE-OMOL | 0.00 | +0.12 | 0/3 | 0.12 | 0.32 | 0.13 |
| DPA4-Air | 0.00 | 0.00 | 0/3 | 0.01 | 0.14 | 0.21 |
| DPA4-Plus | 0.00 | +0.03 | 0/3 | 0.04 | 0.13 | 0.26 |
| AceFF-1.0 | 0.00 | +1.02 | 1/3 | 1.02 | 0.79 | 0.93 |
| AceFF-1.1 | 0.00 | +1.11 | 1/3 | 1.11 | 0.80 | 0.94 |
| AceFF-2.0 | +0.41 | +0.15 | 0/3 | 0.31 | 1.79 | 2.85 |
| OrbMol | −0.05 | −0.03 | 0/3 | 0.04 | 0.06 | 0.55 |
| OrbMol-v2 | −0.01 | −0.03 | 0/3 | 0.03 | 0.10 | 0.04 |
| MACE-POLAR-S | −0.35 | +0.18 | 0/3 | 0.24 | 0.87 | 0.50 |
| MACE-POLAR-M | −0.08 | +0.09 | 0/3 | 0.09 | 0.07 | 0.52 |
| MACE-POLAR-L | −0.03 | +0.14 | 0/3 | 0.14 | 0.42 | 0.35 |
| AIMNet2 0 | +0.16 | −0.31 | 0/3 | 0.31 | 0.44 | 0.55 |
| AIMNet2 1 | −0.16 | −0.19 | 0/3 | 0.39 | 1.28 | 0.46 |
| AIMNet2 2 | −0.02 | +0.01 | 0/3 | 0.31 | 1.22 | 0.54 |
| AIMNet2 3 | +0.04 | −0.14 | 0/3 | 0.45 | 0.89 | 0.43 |
| AIMNet2-NSE 0 | +0.31 | +0.27 | 0/3 | 0.37 | 1.59 | 0.54 |
| AIMNet2-NSE 1 | +0.13 | −0.36 | 0/3 | 0.51 | 0.61 | 0.24 |
| AIMNet2-NSE 2 | +0.46 | −0.16 | 0/3 | 0.35 | 0.33 | 0.33 |
| AIMNet2-NSE 3 | +0.46 | −0.47 | 0/3 | 0.51 | 0.27 | 0.29 |
| AIMNet2-rxn 0 | −0.39 | −0.38 | 0/3 | 0.39 | 0.19 | 0.56 |
| AIMNet2-rxn 1 | −0.51 | −0.20 | 0/3 | 0.38 | 0.64 | 0.58 |

| Model | Hydration: false effect | Hydration: mean error | Hydration: wrong direction | Hydration: absolute error | Ester: absolute error | Diels–Alder: absolute error |
|---|---|---|---|---|---|---|
| AIMNet2-rxn 2 | −0.15 | −0.17 | 0/3 | 0.29 | 1.11 | 0.51 |
| AIMNet2-rxn 3 | −0.49 | −0.37 | 0/3 | 0.37 | 0.20 | 1.10 |

Errors refer to the difference between $NO_2$ and $NMe_2$, averaged over three (hydration), ten (ester) and seven (Diels–Alder) remote bridges. Energies of the two OrbMol models are averages over 24 orientations. Repetition with a second set of orientations changed the remote effects by at most 0.03 kcal/mol for these models.

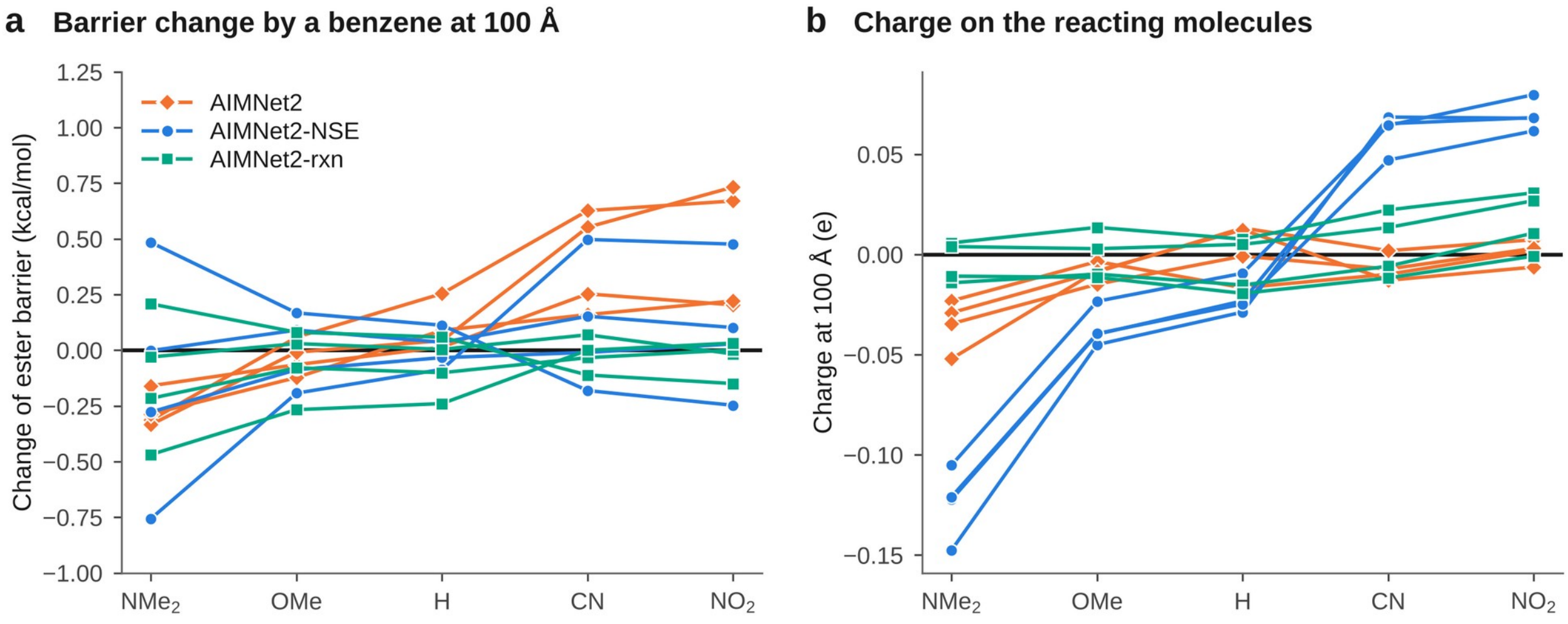

**Figure S3.** Response of the twelve AIMNet2 models to a benzene bearing the indicated substituent at 100 Å. (a) Change of the ester barrier relative to the isolated reaction. (b) Total charge of the reacting molecules in the transition structure. Black lines mark the exact result.

**Table S5.** False effect on the ester barrier as a function of the distance, and largest charge on the reacting molecules at 100 Å.

| Model | 6 Å | 10 Å | 20 Å | 50 Å | 100 Å | 200 Å | Charge (e) |
|---|---|---|---|---|---|---|---|
| AIMNet2 0 | +0.58 | +0.40 | +0.37 | +0.36 | +0.36 | +0.36 | 0.023 |
| AIMNet2 1 | +1.23 | +1.04 | +0.99 | +0.99 | +0.98 | +0.98 | 0.029 |
| AIMNet2 2 | +1.33 | +1.13 | +1.08 | +1.07 | +1.07 | +1.06 | 0.035 |
| AIMNet2 3 | +0.76 | +0.58 | +0.53 | +0.51 | +0.51 | +0.50 | 0.052 |
| AIMNet2-NSE 0 | +1.35 | +1.24 | +1.22 | +1.23 | +1.23 | +1.24 | 0.148 |
| AIMNet2-NSE 1 | +0.18 | +0.08 | +0.08 | +0.10 | +0.10 | +0.11 | 0.123 |
| AIMNet2-NSE 2 | −0.02 | +0.04 | +0.17 | +0.27 | +0.31 | +0.32 | 0.130 |
| AIMNet2-NSE 3 | −0.62 | −0.73 | −0.75 | −0.74 | −0.73 | −0.73 | 0.122 |
| AIMNet2-rxn 0 | +0.10 | −0.01 | 0.00 | +0.01 | +0.01 | +0.01 | 0.015 |
| AIMNet2-rxn 1 | +0.21 | +0.14 | +0.18 | +0.21 | +0.22 | +0.22 | 0.031 |
| AIMNet2-rxn 2 | +0.61 | +0.50 | +0.49 | +0.50 | +0.50 | +0.50 | 0.019 |
| AIMNet2-rxn 3 | −0.28 | −0.40 | −0.38 | −0.36 | −0.36 | −0.36 | 0.027 |

The last column gives the largest absolute charge over the five substituents, for the reactant or the transition structure.

**Table S6.** Correlation between the false effect and the errors for remote substituents in different sets of models.

| Set | Reaction | Number | Signed: Pearson $r$ | Signed: Spearman $\rho$ | Size: Pearson $r$ |
|---|---|---|---|---|---|
| All models | ester | 24 | 0.92 | 0.83 | 0.81 |
| | Diels–Alder | 24 | 0.73 | 0.81 | 0.45 |
| | hydration | 24 | 0.07 | 0.14 | −0.02 |
| Without AceFF-2.0 | ester | 23 | 0.86 | 0.80 | 0.73 |
| | Diels–Alder | 23 | 0.60 | 0.78 | 0.01 |
| | hydration | 23 | 0.06 | 0.11 | −0.01 |
| Twelve AIMNet2 models | ester | 12 | 0.91 | 0.93 | 0.78 |
| | Diels–Alder | 12 | 0.90 | 0.87 | −0.01 |

| Set | Reaction | Number | Signed: Pearson $r$ | Signed: Spearman $\rho$ | Size: Pearson $r$ |
|---|---|---|---|---|---|
| | hydration | 12 | 0.19 | 0.16 | 0.12 |
| Models other than AIMNet2 | ester | 12 | 0.93 | 0.69 | 0.81 |
| | Diels–Alder | 12 | 0.89 | 0.72 | 0.73 |
| | hydration | 12 | 0.03 | 0.30 | −0.14 |
| Models with a nonzero false effect | ester | 18 | 0.96 | 0.94 | 0.88 |
| | Diels–Alder | 18 | 0.81 | 0.79 | 0.56 |
| | hydration | 18 | 0.12 | 0.14 | 0.49 |
| One mean per family | ester | 10 | 0.90 | 0.90 | 0.79 |
| | Diels–Alder | 10 | 0.69 | 0.84 | 0.25 |
| | hydration | 10 | 0.21 | 0.12 | 0.16 |

Signed: false effect against the mean signed error. Size: absolute value of the false effect against the mean absolute error. Values were calculated without rounding. No $p$ values are given, because members of one family are not independent. The families are AIMNet2, AIMNet2-NSE, AIMNet2-rxn, MACE-POLAR, MACE-OMOL, MACE-OFF23, AceFF, DPA4, OrbMol and OrbMol-v2. The sets other than the first and the last and the comparison of sizes were examined after the results were known.

# S4 Further Training

The learning rate and the number of steps were selected for each model and each withheld bridge on a second bridge (Table S7). Table S8 lists the errors for the withheld bridges, including two controls with permuted DFT energies, and Table S9 the results for the seven additional bridges.

**Table S7.** Selected learning rate and number of steps.

| Model | DFT data: biphenyl | DFT data: stilbene | DFT data: terphenyl | DFT data: none | Local: biphenyl | Local: stilbene | Local: terphenyl | Local: none |
|---|---|---|---|---|---|---|---|---|
| AIMNet2 0 | $3\times10^{-4}$; 180 | $1\times10^{-4}$; 240 | $3\times10^{-4}$; 220 | $1\times10^{-4}$; 180 | $1\times10^{-4}$; 240 | $1\times10^{-4}$; 320 | $3\times10^{-4}$; 200 | $3\times10^{-5}$; 280 |
| AIMNet2 1 | $3\times10^{-4}$; 40 | $3\times10^{-5}$; 100 | $3\times10^{-4}$; 280 | $1\times10^{-4}$; 240 | $3\times10^{-5}$; 360 | $1\times10^{-4}$; 240 | $3\times10^{-4}$; 380 | $1\times10^{-4}$; 100 |
| AIMNet2 2 | $3\times10^{-4}$; 220 | $1\times10^{-4}$; 60 | $1\times10^{-4}$; 100 | $1\times10^{-4}$; 160 | $3\times10^{-5}$; 320 | $3\times10^{-5}$; 100 | $3\times10^{-4}$; 140 | $1\times10^{-4}$; 180 |
| AIMNet2 3 | $3\times10^{-4}$; 200 | $3\times10^{-4}$; 160 | $1\times10^{-4}$; 220 | $3\times10^{-4}$; 220 | $1\times10^{-4}$; 320 | $1\times10^{-4}$; 80 | $1\times10^{-4}$; 40 | $1\times10^{-4}$; 300 |
| AIMNet2-NSE 0 | $3\times10^{-4}$; 20 | $3\times10^{-4}$; 200 | $3\times10^{-4}$; 140 | $3\times10^{-4}$; 80 | $3\times10^{-4}$; 60 | $3\times10^{-4}$; 80 | $3\times10^{-4}$; 300 | $3\times10^{-4}$; 240 |
| AIMNet2-NSE 1 | $3\times10^{-4}$; 160 | $3\times10^{-4}$; 80 | $3\times10^{-4}$; 240 | $3\times10^{-4}$; 200 | $3\times10^{-4}$; 260 | $3\times10^{-4}$; 100 | $3\times10^{-4}$; 260 | $1\times10^{-4}$; 260 |
| AIMNet2-NSE 2 | $3\times10^{-4}$; 140 | $1\times10^{-4}$; 80 | $1\times10^{-4}$; 80 | $3\times10^{-4}$; 160 | $3\times10^{-4}$; 100 | $1\times10^{-4}$; 80 | $1\times10^{-4}$; 60 | $3\times10^{-4}$; 160 |
| AIMNet2-NSE 3 | $3\times10^{-4}$; 160 | $3\times10^{-4}$; 200 | $3\times10^{-4}$; 200 | $3\times10^{-4}$; 240 | $3\times10^{-4}$; 140 | $3\times10^{-4}$; 20 | $3\times10^{-4}$; 40 | $3\times10^{-4}$; 120 |
| AIMNet2-rxn 0 | $3\times10^{-5}$; 200 | $3\times10^{-5}$; 20 | $3\times10^{-5}$; 140 | $1\times10^{-4}$; 240 | $3\times10^{-5}$; 320 | $3\times10^{-5}$; 60 | $3\times10^{-5}$; 200 | $3\times10^{-5}$; 400 |
| AIMNet2-rxn 1 | $3\times10^{-4}$; 220 | $1\times10^{-4}$; 20 | $3\times10^{-4}$; 140 | $3\times10^{-4}$; 240 | $3\times10^{-4}$; 240 | $3\times10^{-4}$; 240 | $1\times10^{-4}$; 160 | $1\times10^{-4}$; 300 |
| AIMNet2-rxn 2 | $3\times10^{-4}$; 260 | $1\times10^{-4}$; 60 | $3\times10^{-5}$; 100 | $1\times10^{-4}$; 240 | $3\times10^{-5}$; 40 | $1\times10^{-4}$; 60 | $3\times10^{-4}$; 320 | $1\times10^{-4}$; 280 |
| AIMNet2-rxn 3 | $3\times10^{-4}$; 120 | $3\times10^{-5}$; 40 | $1\times10^{-4}$; 280 | $3\times10^{-4}$; 280 | $3\times10^{-4}$; 380 | $3\times10^{-5}$; 40 | $3\times10^{-5}$; 300 | $3\times10^{-5}$; 380 |

Columns are labeled by the bridge that was withheld from training. Local denotes DFT data and the local correction with $\lambda$ = 4 Å. The number of steps was limited to 300 for DFT data and to 400 for the local correction.

**Table S8.** Mean absolute error of the ester substituent effects for bridges withheld from training.

| Version | Biphenyl | Stilbene | Terphenyl | Mean |
|---|---|---|---|---|
| Released | 0.44 | 0.30 | 0.20 | 0.31 |
| DFT data only | 0.18 | 0.16 | 0.13 | 0.15 |
| DFT data and distance condition | 0.22 | 0.17 | 0.08 | 0.16 |
| DFT data and local correction, $\lambda$ = 4 Å | 0.16 | 0.12 | 0.11 | 0.13 |
| DFT data and local correction, $\lambda$ = 2 Å | 0.13 | – | – | – |
| DFT data and local correction, $\lambda$ = 8 Å | 0.18 | – | – | – |
| Permuted DFT data and distance condition | 0.57 | – | – | – |
| Permuted DFT data and local correction, $\lambda$ = 4 Å | 0.59 | – | – | – |

Averages over twelve models with three training runs each. In the controls with permuted data, the terms that preserve released reaction energies and acidities were omitted.

**Table S9.** Remote effect for the seven ester bridges that were not used in training.

| Version | methylene | ethylene | ether | amine | amide | azo | quaterphenyl | Error | Wrong |
|---|---|---|---|---|---|---|---|---|---|
| DFT | −0.68 | −0.95 | −1.01 | −1.22 | −0.63 | −1.41 | −0.22 | | |
| Released | +0.06 (0.57) | −0.24 (0.57) | −0.18 (0.59) | −0.10 (0.54) | −0.02 (0.56) | −0.83 (0.62) | −0.15 (0.43) | 0.74 | 33/84 |
| Distance condition only | −0.12 (0.12) | −0.36 (0.19) | −0.26 (0.08) | −0.24 (0.08) | −0.13 (0.06) | −0.42 (0.16) | −0.10 (0.05) | 0.64 | 9/252 |
| DFT data only | −0.71 (0.20) | −0.96 (0.27) | −0.91 (0.17) | −0.88 (0.17) | −0.77 (0.19) | −1.25 (0.22) | −0.53 (0.15) | 0.22 | 0/252 |
| DFT data and distance condition | −0.53 (0.20) | −0.84 (0.27) | −0.72 (0.21) | −0.75 (0.21) | −0.58 (0.19) | −1.12 (0.34) | −0.41 (0.17) | 0.28 | 1/252 |
| DFT data and local, λ = 4 Å | −0.83 (0.23) | −1.30 (0.37) | −0.99 (0.22) | −0.97 (0.21) | −0.75 (0.16) | −1.27 (0.25) | −0.26 (0.11) | 0.22 | 0/252 |
| λ = 2 Å[a] | −0.82 (0.22) | −1.34 (0.29) | −0.90 (0.24) | −0.87 (0.22) | −0.63 (0.16) | −0.91 (0.22) | −0.20 (0.06) | 0.26 | 0/252 |
| λ = 4 Å[a] | −0.78 (0.32) | −1.23 (0.47) | −0.88 (0.30) | −0.91 (0.23) | −0.69 (0.22) | −1.20 (0.31) | −0.24 (0.10) | 0.26 | 0/252 |
| λ = 8 Å[a] | −0.54 (0.37) | −0.83 (0.49) | −0.70 (0.35) | −0.65 (0.35) | −0.58 (0.31) | −1.00 (0.37) | −0.29 (0.21) | 0.36 | 18/252 |

Means and, in parentheses, standard deviations over all models. Error is the mean absolute error and Wrong the number of predictions with the wrong sign. [a] DFT data and local correction, with the biphenyl bridge withheld from training. The other trained versions used all bridges of the training set.

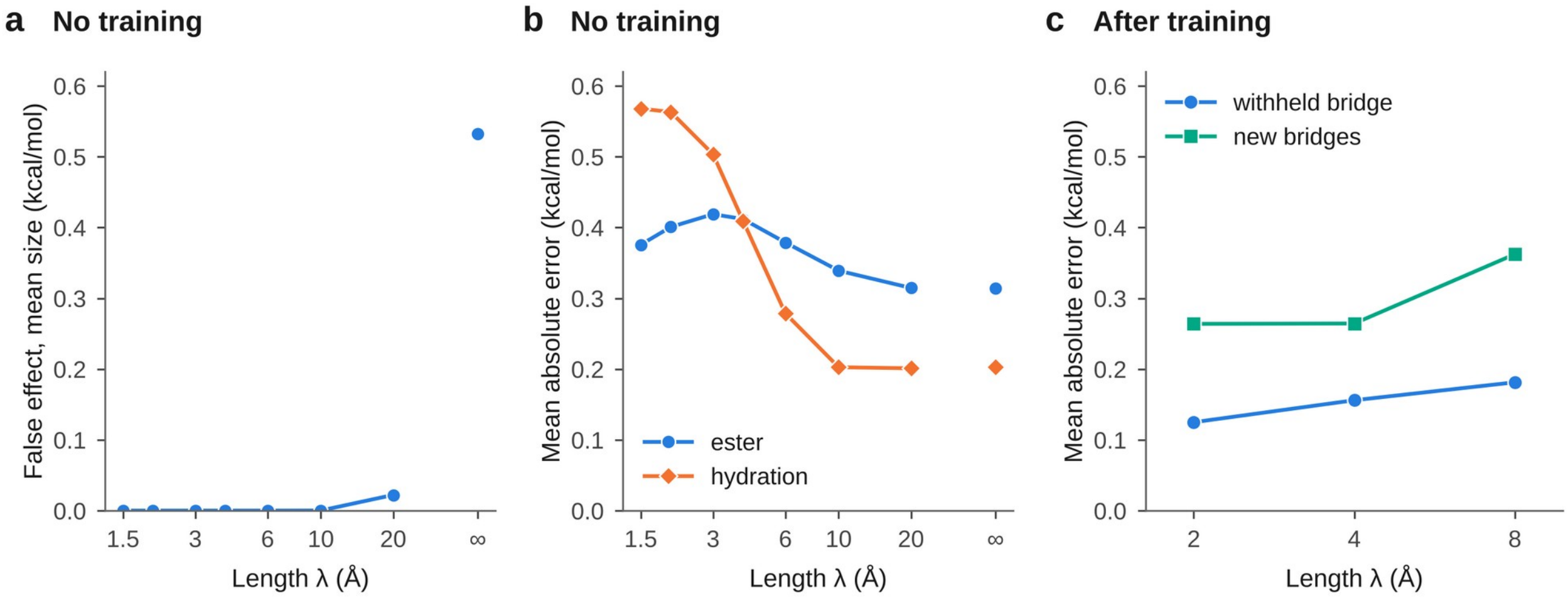

**Figure S4.** Dependence on the length λ of the local charge correction, averaged over twelve AIMNet2 models. (a) Mean absolute value of the false effect on the ester barrier and (b) mean absolute error of the substituent effects of biphenyl, stilbene and terphenyl, for the released weights without training. (c) Mean absolute errors after training with the biphenyl bridge withheld, for the biphenyl ester (withheld bridge, all substituents) and for seven new bridges ($NO_2$ minus $NMe_2$). The symbol ∞ denotes the released model.

Table S10 and Figure S5 contain the results for the Diels–Alder reaction, which was not used in training. The false effect on this reaction increased in size when the models were trained on DFT data alone, although the reaction itself was not part of the data (Table S11). The distance condition, which was applied to the hydration and ester reactions, did not remove it.

**Table S10.** Remote effect for the endo Diels–Alder reaction, which was not used in training.

| Version | biphenyl | stilbene | terphenyl | ether | amine | amide | azo | Error[a] | Error[b] | Wrong |
|---|---|---|---|---|---|---|---|---|---|---|
| DFT | +1.15 | +1.04 | +0.51 | +0.99 | +1.14 | +0.69 | +1.48 | | | |
| Released | +1.26 (0.59) | +1.60 (0.50) | +1.01 (0.48) | +0.96 (0.35) | +1.53 (0.51) | +1.09 (0.42) | +1.36 (0.59) | 0.25 | 0.51 | 0/84 |
| Distance condition only | +1.09 (0.52) | +1.22 (0.58) | +0.82 (0.44) | +0.77 (0.40) | +0.92 (0.52) | +0.86 (0.39) | +1.26 (0.53) | 0.22 | 0.45 | 0/252 |
| DFT data only | +1.42 (0.92) | +1.45 (1.03) | +1.00 (1.00) | +1.11 (0.79) | +1.22 (0.89) | +1.18 (0.85) | +1.52 (0.94) | 0.35 | 0.74 | 14/252 |
| DFT data and distance condition | +1.94 (0.75) | +2.11 (0.67) | +1.57 (0.67) | +1.49 (0.65) | +1.82 (0.73) | +1.57 (0.59) | +2.12 (0.69) | 0.36 | 0.82 | 0/252 |
| DFT data and local, λ = 4 Å | +1.21 (0.46) | +0.98 (0.39) | +0.65 (0.39) | +0.93 (0.46) | +1.23 (0.46) | +0.85 (0.38) | +0.82 (0.33) | 0.18 | 0.39 | 2/252 |
| No training, λ = 2 Å | +0.33 (0.49) | +0.27 (0.30) | +0.16 (0.19) | +0.08 (0.34) | +0.22 (0.39) | +0.30 (0.36) | +0.08 (0.25) | 0.38 | 0.80 | 31/84 |
| No training, λ = 4 Å | +0.88 (0.78) | +0.93 (0.95) | +0.62 (0.82) | +0.42 (0.64) | +0.98 (0.98) | +0.70 (0.84) | +0.60 (0.65) | 0.37 | 0.81 | 21/84 |
| No training, λ = 8 Å | +1.45 (0.41) | +1.63 (0.64) | +1.20 (0.69) | +1.00 (0.36) | +1.71 (0.68) | +1.22 (0.53) | +1.21 (0.41) | 0.27 | 0.54 | 0/84 |

Means and, in parentheses, standard deviations over all models. [a] Mean absolute error of the effects of all four substituents relative to X = H. [b] Mean absolute error of the difference between $NO_2$ and $NMe_2$.

**Table S11.** Size of the false effect at 100 Å before and after training.

| Version | Diels–Alder, $NO_2$ minus $NMe_2$ | Ester, substituted benzenes | Ester, small molecules | Ester, biphenyls and stilbenes |
| --- | --- | --- | --- | --- |
| Released | 0.70 | 0.19 (0.76) | 0.14 (0.69) | 0.26 (0.84) |
| Distance condition only | 0.35 | 0.01 (0.05) | 0.04 (0.26) | 0.04 (0.31) |
| DFT data only | 1.00 | n.d. | n.d. | n.d. |
| DFT data and distance condition | 0.67 | 0.06 (0.53) | 0.12 (0.79) | 0.17 (0.72) |
| DFT data and local, $\lambda = 4$ Å | 0.00 | 0.00 (0.00) | 0.00 (0.00) | 0.00 (0.00) |

Second column: mean absolute value of the false effect defined in the main text. Remaining columns: mean absolute change of the ester barrier caused by a single molecule, with the maximum in parentheses. The benzenes were used in the distance condition. The small molecules ($CH_3NO_2$, $CH_3CN$, pyridine, acetamide, pyrrole, formaldehyde and benzene) and the biphenyls and stilbenes bearing $NO_2$ or $NMe_2$ were not. Models were trained on all bridges of the training set. n.d., not determined.

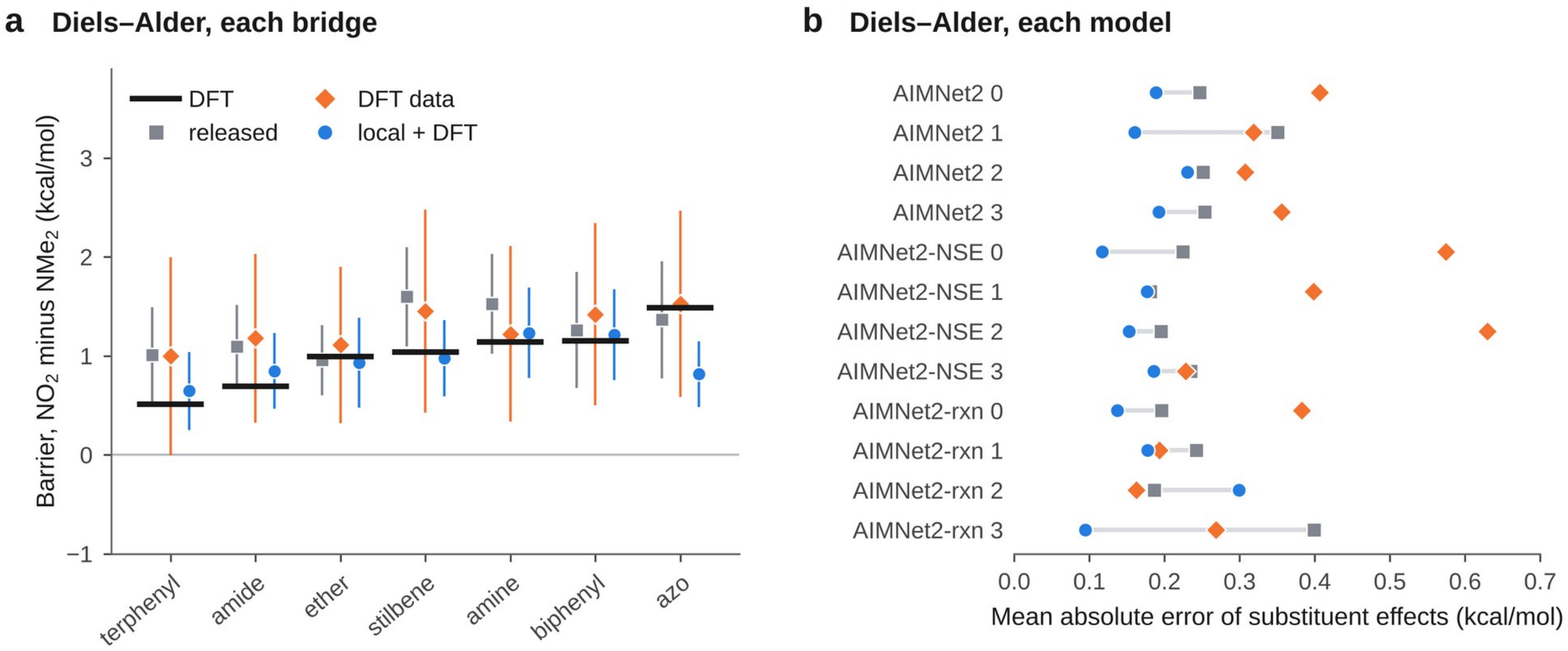

**Figure S5.** Results for the endo Diels–Alder reaction. (a) Remote effect for each bridge. Symbols and vertical bars are means and standard deviations over the released or over all trained models. (b) Mean absolute error of the substituent effects for each model, averaged over three training runs. Local + DFT denotes training on DFT data with the local correction.

**Table S12.** Remote effect for the fully relaxed biphenyl ester.

| Version | Mean | Error | Wrong |
| --- | --- | --- | --- |
| DFT | −0.87 | | |
| Released | −0.30 | 0.61 | 2/12 |
| Distance condition only | −0.22 | 0.67 | 11/36 |
| DFT data only | −0.97 | 0.31 | 0/36 |
| DFT data and distance condition | −0.85 | 0.30 | 0/36 |
| DFT data and local, $\lambda = 4$ Å | −1.06 | 0.36 | 1/36 |

Error is the mean absolute error and Wrong the number of predictions with the wrong sign.

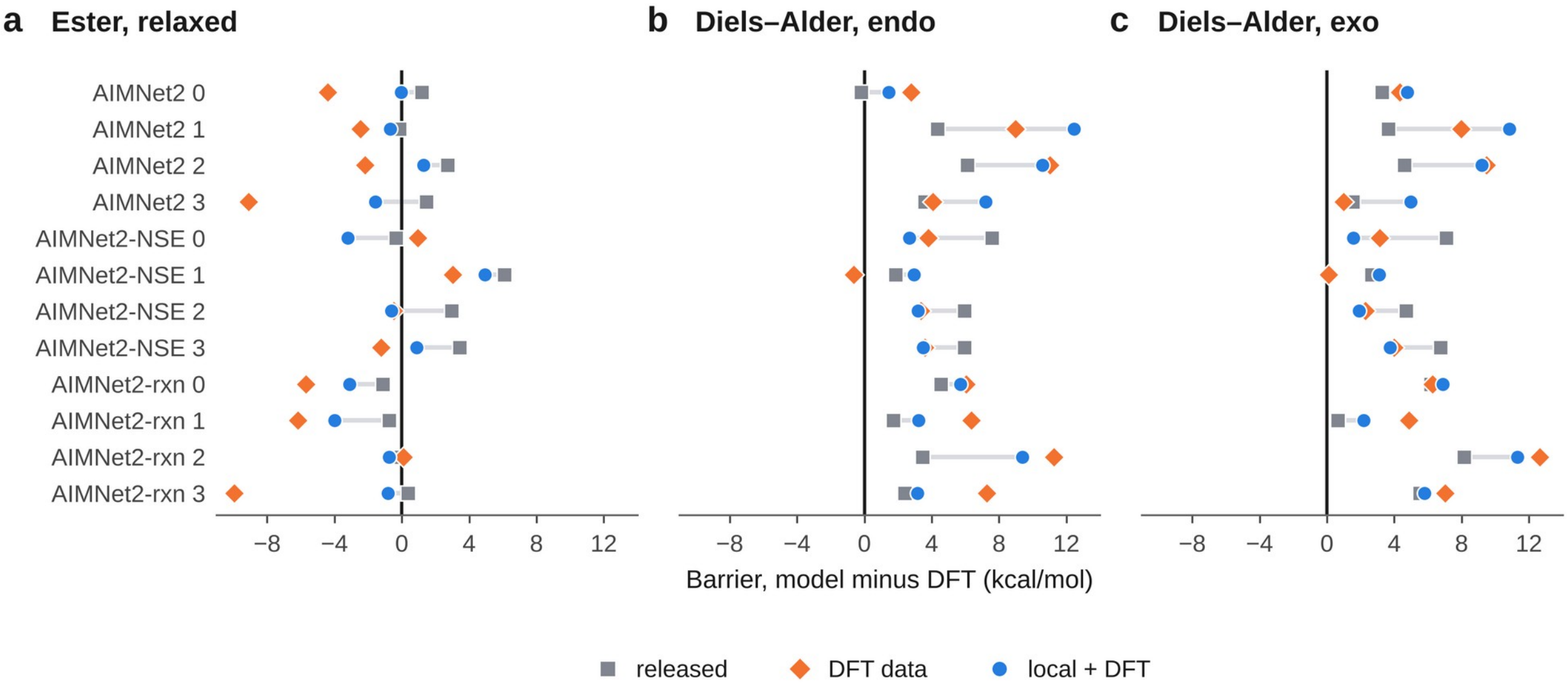

**Figure S6.** Error of the full barriers for each AIMNet2 model. (a) Relaxed biphenyl ester, (b) endo and (c) exo Diels–Alder reaction without a bridge, all for X = H. Trained models are averages over three runs.

**Table S13.** Mean absolute and mean signed errors of the full barriers for X = H.

| Version | Ester, fixed | Ester, relaxed | Diels–Alder, endo | Diels–Alder, exo |
| --- | --- | --- | --- | --- |
| DFT barrier | 28.8 | 27.9 | 13.6 | 14.8 |
| Released | 1.7 (+0.9) | 1.7 (+1.3) | 4.0 (+3.9) | 4.6 (+4.6) |
| Distance condition only | 3.1 (−1.7) | 3.1 (−1.6) | 5.3 (+5.3) | 5.5 (+5.5) |
| DFT data only | 3.9 (−3.1) | 4.0 (−3.1) | 5.8 (+5.7) | 5.3 (+5.3) |
| DFT data and distance condition | 3.0 (−1.1) | 2.9 (−0.8) | 5.6 (+5.6) | 6.0 (+6.0) |
| DFT data and local, $\lambda$ = 4 Å | 2.0 (−0.8) | 2.0 (−0.7) | 5.5 (+5.5) | 5.5 (+5.5) |

Mean signed errors in parentheses. The biphenyl ester is given with the fixed and with the relaxed reacting center. The D3 term of AIMNet2-rxn is included and amounts to −4.77 and −4.64 kcal/mol for the ester with the fixed and with the relaxed center, −8.36 kcal/mol for endo and −8.45 kcal/mol for exo.

# S5 Charged Systems

Charged species were not part of the main study. Preliminary calculations for the deprotonation of benzoic acid with the eight AIMNet2 and AIMNet2-NSE models, which support charged systems, are summarized in Table S14. The false effects are considerably larger than for the neutral reactions. The distance condition largely removed them for the molecules used in this condition, but not for other molecules, and the local correction increased them strongly. In the latter version, the total charge of an ion is still distributed over the whole system. The trained models of this work must therefore not be used for ions in the presence of other molecules.

**Table S14.** Size of the false effect at 100 Å on the deprotonation energy of benzoic acid.

| Version | Substituted benzenes | Small molecules | Biphenyls and stilbenes |
| --- | --- | --- | --- |
| Released | 1.91 (4.13) | 1.38 (3.36) | 2.39 (4.79) |
| Distance condition only | 0.05 (0.17) | 1.28 (5.87) | 0.97 (2.08) |
| DFT data and distance condition | 1.10 (6.60) | 1.91 (12.82) | 2.14 (8.52) |
| DFT data and local, $\lambda$ = 4 Å | 10.14 (39.93) | 8.22 (45.44) | 12.15 (40.52) |

Mean absolute change caused by a single molecule, with the maximum in parentheses. The molecules are those of Table S11.

# S6 Analysis Plan Written before the Test of the Additional Models

The following plan was written on 30 December 2026, after the distant-molecule test had been applied to the twelve AIMNet2 models and before it was applied to any other family. It is reproduced without changes. The correlation in point 6 was calculated from the twelve AIMNet2 models and agrees with Table S6 within rounding.

1. Quantity: change of the $NO_2$ minus $NMe_2$ barrier difference caused by the substituent standing on a separate benzene 100 A away. True value zero.
2. Main test: over model families, this value correlates with the mean signed error of the remote bridges, separately for the ester (10 bridges) and the Diels-Alder reaction (7 bridges). Expected sign: positive.
3. Second test: models with a value above +0.5 for the ester give the wrong direction for most ester bridges, models below do not. The limit 0.5 was read from the 12 AIMNet2 models and is now fixed.
4. Expected zero by construction: MACE-OFF23, MACE-OMOL, DPA4 (no charge balancing between neutral molecules).
5. Not expected: that models without the effect are accurate. They can still give effects that are too weak.
6. Known exception: for the hydration energies the 12 AIMNet2 models show no correlation ($r = 0.19$).

Points 2, 4 and 5 were confirmed. Point 3 was not confirmed. MACE-POLAR-S was the only additional model with a value above +0.5, and it failed for five of ten ester bridges, that is, not for most of them. In contrast, MACE-POLAR-M, MACE-POLAR-L, OrbMol, OrbMol-v2 and all models with a false effect of zero failed for at most one bridge. AceFF-2.0, with a large negative false effect, was not covered by point 3.

## S7 Coordinates, Data and Code

Cartesian coordinates and DFT energies of all structures are provided as a separate file (Coordinates.zip) in xyz format. The file contains the 256 structures used for the comparison of the models, the separate series of direct ester substituents, the substituted exo transition structures, the optimized transition structures of the ester and Diels–Alder reactions, the separate reactants, including the water dimer, and the substituted benzenes of the distant-molecule test. The code of the distant-molecule test, the local charge correction, the training scripts, the trained weights and the output of every model and training run are available at https://github.com/hbatebi/distant-molecule-test. The program check_reaction.py in the same repository applies the test to other reactions of neutral closed-shell molecules. It requires the structures of the unsubstituted reactant and transition structure and a model with an ASE interface, and optionally the substituted structures and DFT values for the second check described in the main text. For the ester and the Diels–Alder reaction without a bridge, it returned the false effects of MACE-POLAR-M listed in Table 1 (−0.14 and +0.86 kcal/mol).

## S8 Comparison with Measured Rate Constants

Table S15 compares the substituent effects for the biphenyl ester with those obtained from the second-order rate constants for the alkaline hydrolysis of methyl 4′-substituted biphenyl-4-carboxylates in 85% (w/w) methanol–water at 30 °C (ref 19 of the main text, Table 2 there). The rate constants of the OMe, H, CN and $NO_2$ compounds are 1.82, 2.59, 5.90 and $6.81 \times 10^{-4}$ L $mol^{-1}$ $s^{-1}$. Independent rate constants of the ethyl esters in 88.7% ethanol at 25 °C (ref 4) give +0.26 kcal/mol for OMe and −0.62 kcal/mol for $NO_2$. No value for $NMe_2$ was reported in either study.

**Table S15.** Substituent effects for the biphenyl ester relative to X = H.

| Method | OMe | CN | $NO_2$ | $NO_2$ minus OMe | Error |
| --- | --- | --- | --- | --- | --- |
| Measured | +0.21 | −0.50 | −0.58 | −0.79 | |
| DFT | +0.17 | −0.54 | −0.61 | −0.78 | 0.04 |
| MACE-OFF23 | +0.17 | −0.41 | −0.44 | −0.62 | 0.09 |
| MACE-OMOL | +0.12 | −0.49 | −0.46 | −0.58 | 0.07 |
| DPA4-Air | +0.16 | −0.50 | −0.55 | −0.71 | 0.03 |
| DPA4-Plus | +0.14 | −0.54 | −0.59 | −0.73 | 0.04 |
| AceFF-1.0 | +0.05 | −0.04 | −0.06 | −0.11 | 0.38 |

| Method | OMe | CN | $NO_2$ | $NO_2$ minus OMe | Error |
| --- | --- | --- | --- | --- | --- |
| AceFF-1.1 | +0.05 | −0.02 | −0.01 | −0.05 | 0.40 |
| AceFF-2.0 | +0.94 | −1.39 | −0.73 | −1.67 | 0.59 |
| OrbMol | +0.16 | −0.48 | −0.58 | −0.74 | 0.03 |
| OrbMol-v2 | +0.15 | −0.47 | −0.54 | −0.69 | 0.04 |
| MACE-POLAR-S | −0.02 | −0.15 | −0.11 | −0.09 | 0.35 |
| MACE-POLAR-M | +0.15 | −0.50 | −0.58 | −0.73 | 0.02 |
| MACE-POLAR-L | +0.12 | −0.39 | −0.40 | −0.52 | 0.13 |
| AIMNet2 0 | +0.31 | −0.19 | −0.12 | −0.42 | 0.29 |
| AIMNet2 1 | +0.15 | +0.30 | +0.57 | +0.42 | 0.67 |
| AIMNet2 2 | +0.43 | +0.57 | +0.92 | +0.48 | 0.93 |
| AIMNet2 3 | +0.24 | +0.37 | +0.56 | +0.32 | 0.68 |
| AIMNet2-NSE 0 | −0.06 | +0.43 | +0.51 | +0.57 | 0.76 |
| AIMNet2-NSE 1 | +0.25 | +0.13 | +0.40 | +0.15 | 0.55 |
| AIMNet2-NSE 2 | +0.37 | −0.08 | −0.05 | −0.42 | 0.37 |
| AIMNet2-NSE 3 | +0.23 | −0.17 | −0.13 | −0.36 | 0.27 |
| AIMNet2-rxn 0 | +0.17 | −0.37 | −0.43 | −0.60 | 0.11 |
| AIMNet2-rxn 1 | +0.06 | −0.11 | −0.07 | −0.13 | 0.35 |
| AIMNet2-rxn 2 | −0.04 | −0.07 | +0.04 | +0.09 | 0.44 |
| AIMNet2-rxn 3 | +0.08 | −0.46 | −0.64 | −0.71 | 0.08 |
| AIMNet2, DFT data only[a] | +0.17 | −0.42 | −0.47 | −0.64 | 0.16 (3/36) |
| AIMNet2, DFT data and distance condition[a] | +0.13 | −0.35 | −0.37 | −0.49 | 0.20 (1/36) |
| AIMNet2, DFT data and local, λ = 4 Å[a] | +0.23 | −0.42 | −0.50 | −0.73 | 0.14 (0/36) |

Values in kcal/mol. Error is the mean absolute deviation from the measured effects of OMe, CN and $NO_2$. [a] Mean over twelve models with three training runs each, with the biphenyl bridge withheld from training; the number of runs with the wrong direction is given in parentheses.

# S9 Separation of the Substituent Effect in the Released AIMNet2 Models

We attempted to determine directly how much of the effect of a bonded substituent is transmitted through the charge correction. Each charge step of AIMNet2 ends with $q_k = q^0_k + f_k m$, where $m$ is the surplus charge divided by the sum of the weights $f$ and has the same value for all atoms of the system (one value for each of the two spin channels in AIMNet2-NSE). If $m$ is held constant in all molecules of a series, it cannot carry information about the substituent or the state of the reaction, and the effect that remains must have been transmitted by the other operations of the model. The difference between the total effect and this remaining effect is referred to as the shared part. The value of $m$ was taken as the mean of the reactant and the transition structure of the compound with X = H. Eight other choices were examined, one of which removed the small net charge that arises when $m$ is held constant. The weights were not changed.

The analysis plan was written on 30 December 2026 before the calculation and required three criteria for the ester. The shared part had to correlate with the false effect (criterion A, $r$ of at least 0.70), the correlation between error and false effect had to decrease to half or less when $m$ was held constant (criterion B), and the range of the shared part over the choices of $m$ had to be smaller than half of its mean size (criterion D of the plan). Criteria A and B were met for the ester, with $r = 0.95$ and a decrease from 0.91 to −0.15, but the range of 0.31 kcal/mol exceeded the limit of 0.24 kcal/mol. For the Diels–Alder reaction, criterion A was met ($r = 0.95$), whereas the second correlation changed from 0.90 to −0.95 and the range of 1.59 kcal/mol exceeded the limit of 0.62 kcal/mol. The analysis therefore does not demonstrate that the false path acts within bonded molecules. One of the eight choices, in which only the identity of the substituent was hidden, was not included in the range. This restriction was not stated in the plan, and including this choice would increase the range to 0.71 and 2.04 kcal/mol.

Two observations are reported without a claim. When the models were trained on DFT data with the global correction, the mean effect for the seven new ester bridges changed by −0.65 kcal/mol and the shared part by −0.73 kcal/mol. With the additional distance condition, the corresponding values were

−0.50 and −0.41 kcal/mol, although the false effect of the substituted benzenes at 100 Å had been largely removed for the ester. Moreover, the shared part is not merely an error, since for AIMNet2-rxn 0, which has a false effect close to zero and reproduces the ester trend, it amounts to −0.50 of −0.75 kcal/mol (Table S16).

**Table S16.** Separation of the mean remote effect in the released AIMNet2 models.

| Model | Ester: false effect | Ester: total | Ester: shared part | Ester: smallest | Ester: largest | Diels–Alder: false effect | Diels–Alder: total | Diels–Alder: shared part | Diels–Alder: smallest | Diels–Alder: largest |
| --- | --- | --- | --- | --- | --- | --- | --- | --- | --- | --- |
| AIMNet2 0 | +0.36 | −0.58 | −0.37 | −0.42 | −0.31 | +0.83 | +1.54 | +1.44 | +1.38 | +2.15 |
| AIMNet2 1 | +0.98 | +0.42 | +0.66 | +0.56 | +0.74 | +0.43 | +1.40 | +1.26 | +1.15 | +1.63 |
| AIMNet2 2 | +1.07 | +0.36 | +0.44 | +0.40 | +0.48 | +0.39 | +1.47 | +1.33 | +1.21 | +1.88 |
| AIMNet2 3 | +0.51 | +0.03 | +0.18 | +0.11 | +0.37 | +0.04 | +1.22 | +1.21 | +1.02 | +1.66 |
| AIMNet2-NSE 0 | +1.23 | +0.73 | +0.81 | +0.52 | +1.01 | −1.55 | +0.46 | −1.24 | −2.15 | +2.42 |
| AIMNet2-NSE 1 | +0.10 | −0.28 | −0.34 | −0.62 | −0.19 | +0.01 | +0.86 | −0.10 | −0.81 | +2.05 |
| AIMNet2-NSE 2 | +0.31 | −0.64 | −0.22 | −1.17 | −0.11 | −1.28 | +0.68 | −0.82 | −1.60 | +2.37 |
| AIMNet2-NSE 3 | −0.73 | −0.97 | −1.00 | −1.30 | −0.91 | −1.64 | +0.71 | −1.10 | −1.91 | +2.67 |
| AIMNet2-rxn 0 | +0.01 | −0.75 | −0.50 | −0.60 | −0.48 | +0.23 | +1.56 | +1.43 | +1.36 | +1.51 |
| AIMNet2-rxn 1 | +0.22 | −0.22 | −0.09 | −0.29 | −0.04 | +0.69 | +1.58 | +1.45 | +1.41 | +1.52 |
| AIMNet2-rxn 2 | +0.50 | +0.25 | +0.46 | +0.35 | +0.46 | +0.50 | +1.51 | +1.40 | +1.37 | +1.46 |
| AIMNet2-rxn 3 | −0.36 | −0.80 | −0.60 | −0.77 | −0.59 | +0.78 | +2.11 | +1.98 | +1.91 | +2.07 |

Mean difference between $NO_2$ and $NMe_2$ for ten (ester) and seven (Diels–Alder) remote bridges. The mean DFT values are −0.86 and +1.00 kcal/mol. The columns smallest and largest give the limits of the shared part for the seven alternative choices of $m$ included in the criterion.